\PassOptionsToPackage{colorlinks=true, allcolors=blue}{hyperref}
\documentclass{article}

\usepackage[english]{babel}
\usepackage{array}
\usepackage{amssymb}
\usepackage{longtable}
\usepackage[letterpaper,top=2cm,bottom=2cm,left=3cm,right=3cm,marginparwidth=1.75cm]{geometry}

\usepackage{amsmath}
\usepackage{graphicx}
\usepackage{orcidlink}  
\usepackage[colorlinks=true, allcolors=blue]{hyperref}

\title{Determinism, superdeterminism,  and measurement independence in Bell-type setups}
\author{Francesco Giacosa \orcidlink{0000-0002-7290-9366} \\ \\  Institute of Physics, Jan Kochanowski University, Kielce Poland}

\date{}

\begin{document}
\maketitle

\begin{abstract}
We discuss determinism and superdeterminism in the context of Bell-type setups by treating measurement settings and measurement outcomes on the same footing. Namely, in a fully deterministic description, not only the outcomes (answers), but also the measurement settings (questions) must be predetermined. As we show within a general and microscopic deterministic framework, the observed conditional probabilities typically used in Bell studies can be expressed in terms of underlying ontic response functions, taking values 0 or 1, and their ensemble averages.
Starting from this observation, we show in detail how the usual Bell framework, including measurement independence, is recovered under quite natural microscopic assumptions, in particular when the local and shared hidden variables are independent of one another and each measurement setting is determined solely by the corresponding local variable. Relaxing measurement independence allows for superdeterministic
correlations that can violate Bell inequalities and, in principle,
reproduce quantum correlations within a local deterministic framework. Explicit deterministic models, developed for CHSH and Bell--Wigner-type systems, illustrate, within a realization of our microscopic approach, how correlations exceeding the local boundary may emerge.
However, as the general arguments and the specific models show, superdeterminism also permits correlations \textit{beyond} those allowed by quantum theory, raising a fundamental question: what mechanism, if any, selects precisely the quantum correlations observed in Nature and excludes all others?
\end{abstract}

\section{Introduction}

Bell's theorem is one of the most fundamental results concerning the
foundations of quantum mechanics (QM) \cite{Bell:1964kc}. In its simplest
form, two distant measurement experimenters or operators, conventionally denoted by Alice
(observer 1) and Bob (observer 2), perform measurements specified by settings
$q_1=1,2,...$ and $q_2=1,2,...$ and record the corresponding outcomes $a_1=\pm 1$ and $a_2 = \pm 1$,
respectively. 

A hidden-variable description introduces a variable $\lambda$, representing
the \textit{shared resources} relevant for the correlations between the two
experiments. First, \textit{Bell locality} means that, for each fixed value of $\lambda$, the joint conditional
probability $p(a_{1},a_{2}|q_{1},q_{2},\lambda)$ can be factorized into the two site-local
conditional probabilities $p_{1}(a_{1}|q_{1},\lambda)$ and 
$p_{2}(a_{2}|q_{2},\lambda)$ \cite{Bell:1975uz,Bell:1977,Brunner:2013est,Alford:2015xpa}:
\begin{equation}
p(a_{1},a_{2}|q_{1},q_{2},\lambda) = p_{1}(a_{1}|q_{1},\lambda) p_{2}%
(a_{2}|q_{2},\lambda) \text{ .} \label{eq:BellLocalityIntro}%
\end{equation}
Second,  the distribution of the hidden variable $\rho(\lambda|q_{1},q_{2})$ is assumed to be independent of the
measurement settings, i.e.
\begin{equation}
\rho(\lambda|q_{1},q_{2})=\Lambda(\lambda) \text{ ,} \label{eq:MIIntro}%
\end{equation}
denoted as
\emph{measurement independence} \cite{Hall:2015lil}. This requirement is sometimes
linked to the notion of ``freedom'' of the experimenters to choose their
settings \cite{Price:1996ix}. Such terminology, however, can be misleading, especially in the context of a fully deterministic approach as the one considered in this work,  where no such freedom can in principle exist.

Combining locality and measurement
independence gives the familiar Bell form for the conditional probability of local models: 
\begin{equation}
p(a_{1},a_{2}|q_{1},q_{2}) = \int d\lambda\,\Lambda(\lambda) p_{1}(a_{1}%
|q_{1},\lambda) p_{2}(a_{2}|q_{2},\lambda) \text{ .} 
\label{eq:BellFormIntro}%
\end{equation}
For suitable choices of questions and answers, this representation leads to
Bell inequalities. QM predicts, and experiments observe,
correlations that violate these inequalities \cite{Clauser:1969ny,Clauser:1978ng,Aspect:1982,Larsson:2014rzp,Hensen:2015,Kaiser:2020fut}. One possible reaction to this violation is to retain locality expressed in Eq. (\ref{eq:BellLocalityIntro}), while
abandoning measurement independence introduced in Eq. (\ref{eq:MIIntro}). This interpretation of QM is commonly named
superdeterminism, e.g. Refs.~\cite{Hall:2010zzf,Hossenfelder:2019shy,
Waegell:2025lcz}: $\rho(\lambda|q_{1},q_{2})\neq\Lambda(\lambda)$. In this framework, the hidden variables relevant for the outcomes are statistically
correlated with the measurement settings, providing a way
to reconcile Bell-inequality violations with locality. 

Explicit superdeterministic constructions
were developed in the past by Brans~\cite{Brans:1988}, Degorre \textit{et al.}
\cite{Degorre:2005uzg}, Hall, and others; see
Ref.~\cite{Hall:2015lil,Ciepielewski:2020lav} for a general discussion. Brans also emphasized that a fully deterministic description must
treat measurement settings and outcomes on the same footing, and
argued that correlations between the settings and the hidden variables
may arise naturally within such a framework.
Typically,
measurement-dependent models take a distribution of the form
$\rho(\lambda|q_1,q_2)$ as their starting point and investigate how
much measurement dependence is required to reproduce given
correlations. 

However, the idea of superdeterminism 
 has also been criticized on various
grounds \cite{BellShimonyHorneClauser:1985,Maudlin:2011,SenValentini:2020}, a well-known objection being illustrated by the so-called
\textit{tobacco company syndrome}
\cite{Hossenfelder:2019shy,Maudlin:2011}. Allowing arbitrary hidden
correlations could, in principle, undermine ordinary causal inference
from statistical data. For instance, one may imagine hidden variables
such that only those people who would in any case develop lung cancer
are also strongly attracted to nicotine and become heavy smokers. In
this way, smoking and lung cancer would appear strongly correlated even
though smoking itself would not be the cause. 
Putting it in more general terms, while it is usually accepted that
correlation does not imply causation, unrestricted superdeterminism
seems to allow any observed correlation to be explained without
a direct causal connection between the correlated events.

The purpose of the present work is to discuss these issues by
starting one step further back than the usual formulation of
Bell's theorem. In a
fully deterministic and general description, not only the answers $a_{1}=\pm1$ and $a_2=\pm1$, but
also the questions
$q_{1}=1,2,...$ and $q_{2}=1,2,...$ that are actually asked, must arise from
the underlying deterministic evolution. We therefore treat a measurement event
as the pair
\begin{equation}
E_{i}=(a_{i},q_{i}) \text{ with } i=1,2 \text{ ,}
\end{equation}
and introduce deterministic `ontic' 0-1 response functions for these complete events. The
measurement settings/questions are thus not external parameters at the fundamental
level, but physical events to be described by the theory itself. This
elementary starting point allows us to ask directly under which conditions the
standard Bell expression (\ref{eq:BellFormIntro}) emerges.
We show that measurement independence can indeed be recovered if
certain quite natural microscopic conditions are met. To this end,
we introduce the notion of microscopic independence of the questions
from the shared hidden variable $\lambda$, as well as the weaker
notion of statistical question-selection independence. Together
with the factorization of the underlying ensemble distribution,
either condition is sufficient to recover measurement independence
in Eq.~(\ref{eq:MIIntro}).
Our emphasis thus differs from that of Brans: while he argued
that measurement dependence may arise naturally within a fully
deterministic description, we stress that measurement independence
may be equally natural.

If these conditions are not fulfilled, measurement independence need
not hold. A setting-dependent distribution
$\rho(\lambda|q_1,q_2)$ then emerges from the underlying deterministic
description, in which settings (questions) and outcomes (answers) are
treated on the same footing, rather than being introduced as
independent external ingredients. In particular, it is ultimately
determined by the aforementioned ontic response functions and the
underlying ensemble probabilities. Abandoning measurement independence
enlarges the accessible correlation space beyond the Bell-local region
and may allow both quantum and post-quantum correlations; see, e.g.,
Refs.~\cite{Popescu:1994kjy,Scarani:2006sob,Acin:2008nje,
Masanes:2005njk,Navascues:2007zcm,Gazdzicki:2026dev}.
Statistical no-signalling is then no longer guaranteed.

We illustrate these features both generally and through explicit
deterministic models for the standard
Clauser--Horne--Shimony--Holt (CHSH) configuration
\cite{Clauser:1978ng} and for a three-setting Bell--Wigner-type
construction related to the synchronous inequalities of
Ref.~\cite{Rodrigues:2017sbc} and to the tetrahedral formulations of
Refs.~\cite{Gazdzicki:2026grg,Giacosa:2026yux}.
The examples include measurement-independent realizations as well as
measurement-dependent ones reaching the quantum boundary and extending
beyond the quantum region. In each case, the distribution of the
shared hidden variable $\rho(\lambda|q_1,q_2)$ emerges upon
conditioning the underlying ensemble on the questions that actually
occur. In this sense, the present construction provides an explicit
microscopic realization of the setting-dependent distributions
appearing in established measurement-dependent models.

The article is organized as follows. In Sec.~2 the general deterministic
framework is introduced, and we show that measurement independence is
not guaranteed. In Sec.~3 we identify simple sufficient conditions
under which measurement independence is recovered within a fully
deterministic setup. In Sec.~4 these conditions are relaxed and explicit
measurement-dependent models are constructed, including correlations
outside the Bell-local and quantum regions. Section~5 contains our
conclusions. Appendix~\ref{appA} discusses no-signalling, while
Appendix~\ref{app:probability_dictionary} provides a dictionary of the
probability functions used throughout the paper.

\section{Deterministic approach}

\subsection{Basic definitions}
Let us consider the first observer, Alice, at a given location 1, where she observes a certain event $E_{1}$ at $t=0$. To be specific, we may start with only two mutually exclusive  
outcomes: $E_{1}=\pm 1$. For instance, $E_{1}=1$ means that the photon goes through the polarizer, or there is ice cream in
the freezer; conversely, $E_{1}=-1$ means the opposite: the photon is blocked, or there is no ice cream there. 

\begin{figure}[ht]
\centering
\includegraphics[width=0.95\textwidth]{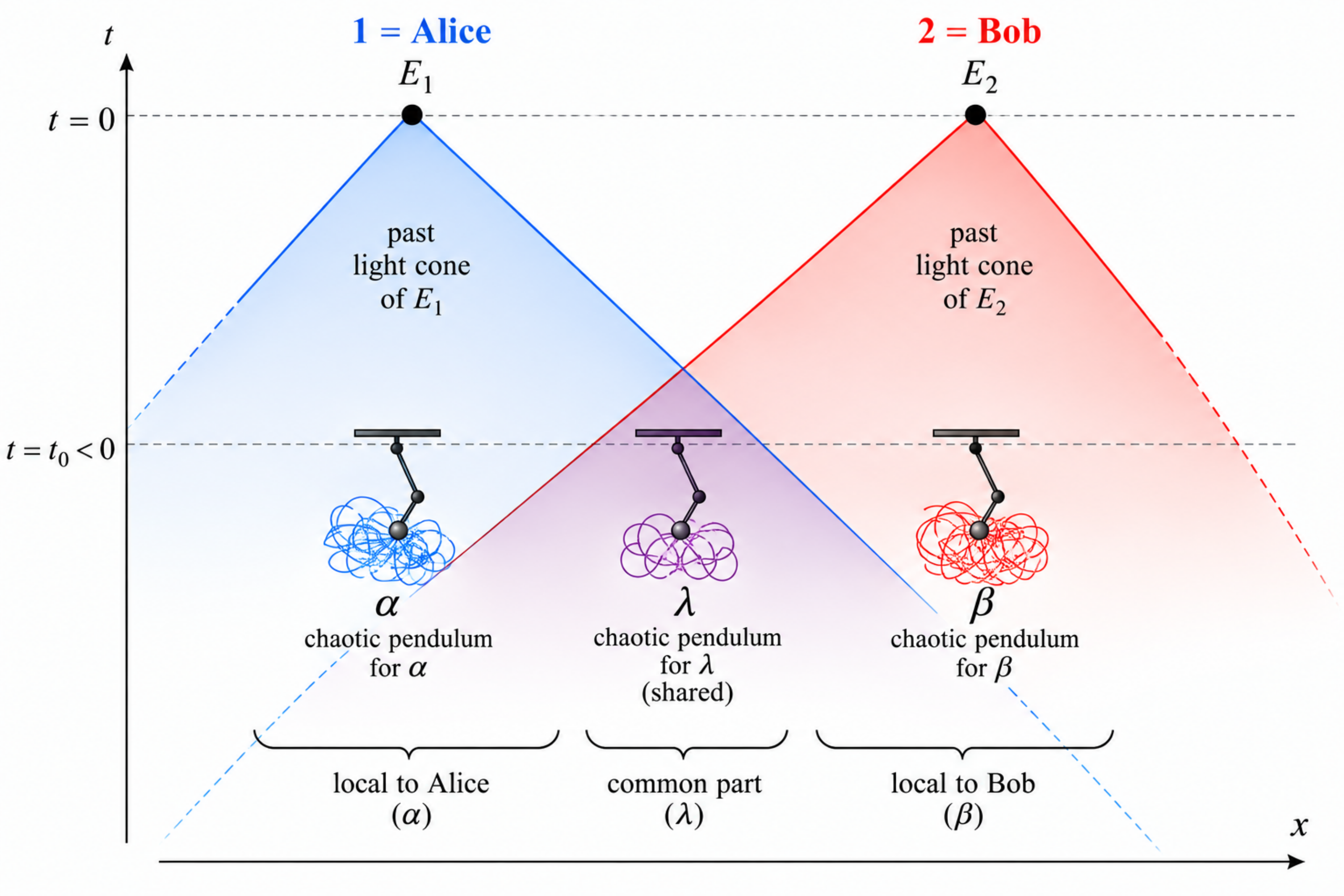}
\caption{Schematic spacetime representation of the hidden variables.
The events $E_1$ and $E_2$ associated with observers $1 \equiv$ Alice and $2 \equiv$ Bob take
place at $t=0$. At a convenient past time $t=t_0<0$, three chaotic
pendulums make manifest the values of the local resources $\alpha$
and $\beta$ and of the shared resource $\lambda$. The overlap of the
past light cones provides an intuitive visualization of the shared
resource. The figure should not be interpreted as implying that the
variables are generated at $t_0$: in the deterministic description
their values are fixed by the preceding evolution.}
\label{fig:hiddenvariables}
\end{figure}

The zero--one indicator of whether the event $E_1$ takes place at
$t=0$ is given by the \textit{response} function
\begin{equation}
R_{1}(E_{1},\alpha,\lambda)=\text{either }0\text{ or }1 \text{ , }
\end{equation}
where 1 means that the event $E_1$ takes place and 0 that it doesn't. 
The labels $\alpha,\lambda$ are the appropriate hidden variables that fully specify the event
$E_{1}$.
We introduce two variables, $\alpha,\lambda$, instead of a single one,
because $\lambda$ will represent the variable shared with the second observer,
Bob. More specifically, we imagine that at a given suitable past time, the pair
$\alpha,\lambda$ describes the information contained in the past light cone of Alice, with $\lambda$ referring to the intersection with Bob's light cone; see Fig. \ref{fig:hiddenvariables} and the next subsection. Models are discussed in Sec. 4.

We stress that our approach is fully deterministic: the function $R_1$ refers to an `ontic' probability. Either yes, or no. \textit{Tertium non datur}. Clearly, the sum fulfills the constraint
\begin{equation}
R_{1}(1,\alpha,\lambda)+R_{1}(-1,\alpha,\lambda)=1
\qquad \forall \alpha,\lambda \text{ ,}
\end{equation}
because either there is ice cream, or there isn't, for each specific
$\alpha,\lambda$ pair. Namely, throughout this work, the elementary
alternatives are assumed to be mutually exclusive and exhaustive: for
each microscopic state, exactly one (and only one) of them is realized.

A concrete example is useful. For instance, having
\begin{equation}
R_{1}(1,2,15)=0\text{ and }R_{1}(-1,2,15)=1\text{  }%
\end{equation}
means that there is no ice cream in Alice's freezer for $\alpha=2$ and $\lambda=15$. \textit{Period.}

Let us introduce the function $g_{1}(\alpha,\lambda) \geq 0$ as the probability
distribution of the two hidden variables $\alpha$ and $\lambda$. This means the following: the exact values of $\alpha$ and $\lambda$ are fixed but unknown during a given run. Upon repeating the
experiment many times, at each run a different pair of $\alpha,\lambda$
is realized following the probability density $g_1(\alpha,\lambda)$; see also Sec. 2.2. In doing so, we assume that the other conditions remain invariant. As a consequence, the probability that the event $E_{1}$
takes place is obtained by integrating over the hidden variables:
\begin{equation}
p_{1}(E_{1})=\int d\alpha d\lambda R_{1}(E_{1},\alpha,\lambda)g_{1}%
(\alpha,\lambda) \text{ with} \int d\alpha d\lambda g_{1}%
(\alpha,\lambda)=1 \text{ .}
\label{p1e1}
\end{equation}

Next, we consider a second event $E_{2}$ at time $t=0$, described by the variables $\beta, \lambda$ at location 2, where Bob sits (see Fig. 1). Here we have an analogous ontic probability:%
\begin{equation}
R_{2}(E_{2},\beta,\lambda) \text{ either 0 or 1.}
\end{equation}
Following the same steps:%
\begin{equation}
p_{2}(E_{2})=\int d\beta d\lambda R_{2}(E_{2},\beta,\lambda)g_{2}%
(\beta,\lambda) \text{ .}
\end{equation}
 
We then turn our attention to the joint probability function $p(E_{1},E_{2}).$
For instance, $p(1,1)$ is the probability that both $E_{1}=1$ and $E_{2}=1$ take place (ice cream in both freezers), while $p(1,-1)$ means that $E_{1}=1$ and $E_{2}=-1$ are realized (ice cream in Alice's freezer, no ice cream in Bob's one), and so on.
The corresponding underlying deterministic response function reads
\begin{equation}
R(E_{1},E_{2},\alpha,\beta,\lambda)\text{ is also either $0$ or $1$, }%
\end{equation}
together with
\begin{equation}
    R(1,1,\alpha,\beta,\lambda)+ R(1,-1,\alpha,\beta,\lambda)+ R(-1,1,\alpha,\beta,\lambda)+ R(-1,-1,\alpha,\beta,\lambda)=1 \text{ .}
\end{equation}
For instance, for $\alpha=2,\beta=3,\lambda=15$, we might have:
\begin{align}
R(1,1,2,3,15)  &  =0\text{ , }R(1,-1,2,3,15)=0 \text{ ,}\\
R(-1,1,2,3,15)  &  =1\text{ , }R(-1,-1,2,3,15)=0 \text{ .}
\end{align}
This means that $E_{1}=-1$ and $E_{2}=1$ take place: Alice has no ice cream, Bob does. Again, no other option is possible in this run.

Under the local deterministic construction adopted here, the joint
response is assumed to be composed from the two site-local responses
according to
\begin{equation}
R(E_{1},E_{2},\alpha,\beta,\lambda)=R_{1}(E_{1},\alpha,\lambda)R_{2}%
(E_{2},\beta,\lambda) \text{ .}
\end{equation}
By denoting $g(\alpha,\beta,\lambda) \geq0$ as the underlying joint probability
distribution for the $3$ hidden variables, we get:
\begin{align}
p(E_{1},E_{2})  &  =\int d\alpha d\beta  d\lambda R(E_{1},E_{2},\alpha
,\beta,\lambda)g(\alpha,\beta,\lambda)   =\int d\alpha d\beta  d\lambda R_{1}(E_{1},\alpha,\lambda)R_{2}(E_{2}%
,\beta,\lambda)g(\alpha,\beta,\lambda) \text{ ,}
\end{align}
with $\int d\alpha d\beta d\lambda g(\alpha, \beta, \lambda)=1$.
From this equation, the probability of the event $E_1$ is re-expressed as:
\begin{align}
p_1(E_{1})  &  =p(E_{1},1)+p(E_{1},-1)  =\int d\beta d\alpha d\lambda R_{1}(E_{1},\alpha,\lambda)\left[
R_{2}(1,\beta,\lambda)+R_{2}(-1,\beta,\lambda)\right]  g(\alpha,\beta
,\lambda) \nonumber \\
&  =\int d\beta d\alpha d\lambda R_{1}(E_{1},\alpha,\lambda)g(\alpha
,\beta,\lambda) =\int d\alpha d\lambda R_{1}(E_{1},\alpha,\lambda)\int d\beta
g(\alpha,\beta,\lambda) \text{ .}
\end{align}
 Ergo, by comparison with Eq. (\ref{p1e1}) we obtain:
\begin{equation}
g_{1}(\alpha,\lambda)=\int d\beta g(\alpha,\beta,\lambda) \text{ .}
\end{equation}
Similarly, for the second observer:
\begin{equation}
g_{2}(\beta,\lambda)=\int d\alpha g(\alpha,\beta,\lambda) \text{ .}
\end{equation}
These equations are general and apply to deterministic local models, regardless of the validity of measurement independence in Eq. (\ref{eq:MIIntro}).

\subsection{Past-light cone interpretation of the hidden variables}

It is useful to clarify the meaning of the variables $\alpha$, $\beta$,
and $\lambda$ in relation to spacetime and to the ensembles introduced
above. Consider the two events $E_1$ and $E_2$ taking place at $t=0$.
We assume that a suitable past time $t=t_0<0$ can be chosen at which
the distinction between local and shared resources admits a simple
physical visualization, as illustrated in Fig.~1.

For instance, we consider three chaotic pendulums whose positions
at $t=t_0$ make manifest the realized values of $\alpha$, $\lambda$,
and $\beta$, respectively. The variable $\alpha$ represents a resource
entering the deterministic description of $E_1$ only, $\beta$ a
resource entering the deterministic description of $E_2$ only, while
$\lambda$ represents a resource shared by the deterministic
descriptions of both events. Thus,
the previously introduced deterministic response functions
$R_1=R_1(E_1,\alpha,\lambda)$ and
$R_2=R_2(E_2,\beta,\lambda) 
$
follow. 

The ensemble interpretation is important here: we imagine many
realizations, or equivalently many copies, of the same macroscopic
experimental setup. The macroscopic conditions are kept fixed, while
the microscopic hidden variables may differ from one realization to
another. Thus, in the $r$-th realization one has a definite triple

\begin{equation}
(\alpha_r,\beta_r,\lambda_r) \text{ ,}
\end{equation}
which is here made visible by the positions of the three
pendulums at $t=t_0$. Another realization may correspond to a
different triple $(\alpha_s,\beta_s,\lambda_s)$. The distribution
$g(\alpha,\beta,\lambda)$
describes the statistical occurrence of these different realizations.

It should be stressed that the pendulums do not ``choose'' or generate
the values of $\alpha$, $\beta$, and $\lambda$ at $t_0$. In a fully
deterministic description, their states at $t_0$ are themselves
determined by the preceding evolution. The pendulums merely provide a
convenient physical realization in which the corresponding hidden
variables become readable. Thus, the different triples appearing in
the ensemble are not randomly created at $t_0$, but correspond to
different deterministic microscopic histories compatible with the
same macroscopic experimental conditions. In this sense, the 
labels are atemporal and would exist also without the pendulums.

The pendulum example also makes clear that physically distinct
resources need not be statistically independent. Consider, for
example, only the two variables $\alpha$ and $\lambda$. If the
two variables represented by the pendulums are statistically
independent, their joint distribution factorizes as
$g_1(\alpha,\lambda)
=
A(\alpha)\Lambda(\lambda) $.
This special case does not always hold: the two pendulums might
be identical and have identical initial conditions, thus their subsequent
motion would then remain correlated and, in the idealized case
$\alpha=\lambda$, one could write schematically
\begin{equation}
g_1(\alpha,\lambda)
=
A(\alpha)\delta(\alpha-\lambda) \text{ .}
\end{equation}

Considering the whole system, the variables $\alpha$, $\beta$, and
$\lambda$ may themselves have correlated initial conditions or a
common origin in the more distant past. Therefore, in general,
\begin{equation}
g(\alpha,\beta,\lambda)
\neq
A(\alpha)B(\beta)\Lambda(\lambda).
\end{equation}
The factorized form
$
g(\alpha,\beta,\lambda)
=
A(\alpha)B(\beta)\Lambda(\lambda) $,
to be used later on, is therefore an additional (and, as we shall argue, natural) statistical
assumption that, however, does not follow from determinism or from the fact that
the three resources can be represented by physically distinct systems
at $t=t_0$.

\subsection{Deterministic setup for both answers (experimental results) and
questions (detector setting)}

The events $E_{1}$ and $E_{2}$ are not restricted to simple $\pm 1$
outcomes, but can be more general. For our purposes and for definiteness, we write the whole event
at the first measurement station as
\begin{equation}
E_{1}=(a_{1},q_{1}) \text{ ,}
\end{equation}
where
\begin{equation}
a_{1}=\pm1\text{ , }\qquad q_{1}=1,2,3 \text{ .}
\end{equation}
There are therefore six possible realizations of $E_{1}$. (Clearly, the treatment of a generic number of outcomes is possible). We interpret
$a_{1}$ as an answer and $q_{1}$ as a question, or, equivalently,
$a_{1}$ as the measurement outcome and $q_{1}$ as the detector setting. The response function for the event $E_1=(a_1,q_1)$ is therefore
\begin{equation}
R_1(a_1,q_1,\alpha,\lambda) = \text{ either 0 or 1.}
\end{equation}
For each $(\alpha,\lambda)$, we require that:
\begin{equation}
 R_1(1,1,\alpha,\lambda) + R_1(-1,1,\alpha,\lambda) +  R_1(1,2,\alpha,\lambda) + R_1(-1,2,\alpha,\lambda)+ R_1(1,3,\alpha,\lambda)+ R_1(-1,3,\alpha,\lambda) =1 \text{ ,}   \nonumber
\end{equation}
because one, and only one, out of the six possible outcomes must be realized. 

We stress once more that, in the deterministic description considered
here, the entire event is fixed: both the obtained answer and the posed
question are determined. This is a crucial point of our approach:
answers and questions are part of the same event.
For instance, for a definite choice $\alpha=2$ and
$\lambda=15$, we might have
\begin{align}
R_{1}(1,1,2,15)  & =0\text{ , }\qquad
R_{1}(-1,1,2,15)=0\text{ ;} \nonumber \\
R_{1}(1,2,2,15)  & =1\text{ , }\qquad
R_{1}(-1,2,2,15)=0\text{ ;} \nonumber \\
R_{1}(1,3,2,15)  & =0\text{ , }\qquad
R_{1}(-1,3,2,15)=0\text{ .}
\end{align}
For this particular choice of the
hidden variables, the question/setting is
$q_{1}=2$ and the outcome/answer is $a_{1}=1$. 

As before, upon averaging over the ensemble of hidden labels $\alpha,\lambda$, the probability of the event $E_{1}=(a_1,q_1)$ is given by: 
\begin{equation}
p_{1}(a_{1},q_{1})=\int d\alpha d\lambda R_{1}(a_{1},q_{1},\alpha
,\lambda)g_{1}(\alpha,\lambda) \text{ .}
\end{equation}
This is simply the extension of Eq. (\ref{p1e1}).
As mentioned in the introduction, the discussion of Bell inequalities makes use of conditional probabilities. We thus need to evaluate them within our framework. We start here with $p_{1}(a_{1}|q_{1})$, which is the probability that the answer $a_{1}$ occurs assuming that the question $q_{1}$ is asked:
\begin{equation}
p_{1}(a_{1}|q_{1})=\frac{p_{1}(a_{1},q_{1})}{p_{1}(1,q_{1})+p_{1}(-1,q_{1})} = \frac{p_{1}(a_{1},q_{1})}{p_1(q_1)} \text{ ,}
\end{equation}
where
\begin{equation}
p_1(q_1)=p_{1}(1,q_{1})+p_{1}(-1,q_{1}) 
\end{equation}
is the probability that the question $q_1$ is posed at location 1. 

Notice that, for notational economy, we use the same symbol $p_1$ for the different
probability functions introduced at the various levels of the
construction; the arguments make clear which quantity is meant. The most fundamental entry is $p_1(a_1,q_1,\alpha, \lambda)=R_1(a_1,q_1,\alpha, \lambda)$ (either 0 or 1, ontic). Then, above we have constructed $p_1(a_1,q_1)$ and $p_1(q_1)$. Moreover, one can also build
\begin{equation}
p_1(a_1)=p_1(a_1,q_1=1)+p_1(a_1,q_1=2)+p_1(a_1,q_1=3)  \text{ , }
\end{equation}
with the normalization
\begin{equation}
p_1
=
p_1(a_1=1)+p_1(a_1=-1)
=
1
\text{ ,}
\end{equation}
since one of the two mutually exclusive outcomes is necessarily realized (a certain answer is given).

This convention avoids a proliferation of separate function names. Whenever
ambiguity could arise, the relevant variables are displayed explicitly in the
arguments. Appendix~\ref{app:probability_dictionary} summarizes all the different probability functions used in
this manuscript.

Analogously, for the second observer:
\begin{equation}
p_{2}(a_{2}|q_{2})=\frac{p_{2}(a_{2},q_{2})}{p_2(q_2)} \text{ .}
\end{equation}
Next, the joint probability for $E_{1}$ and $E_{2}$ takes the form:
\begin{equation}
p(a_{1},q_{1},a_{2},q_{2})=\int d\beta d\alpha d\lambda R_{1}(a_{1}%
,q_{1},\alpha,\lambda)R_{2}(a_{2},q_{2},\beta,\lambda)g(\alpha
,\beta,\lambda) \text{ .}
\end{equation}
In turn, the conditional probability of getting the answers $a_{1,2}$ given the questions $q_{1,2}$ reads: 
\begin{align}
p(a_{1},a_{2}|q_{1},q_{2}) & = \frac{p(a_{1},q_{1},a_{2},q_{2})}{p(1,q_{1},1,q_{2})+p(1,q_{1}%
,-1,q_{2})+p(-1,q_{1},1,q_{2})+p(-1,q_{1},-1,q_{2})} \nonumber \\
&  =\frac{p(a_{1},q_{1},a_{2},q_{2})}{p(q_1,q_2)} \text{ ,}
\end{align}
where
\begin{equation}
p(q_1,q_2)=p(1,q_{1},1,q_{2})+p(1,q_{1}%
,-1,q_{2})+p(-1,q_{1},1,q_{2})+p(-1,q_{1},-1,q_{2}) 
\label{pq1q2}
\end{equation}
is the probability that the questions $q_1$ and $q_2$ are asked at locations 1 and 2, respectively. 

Finally, for future purposes, we define `question' and `answer' functions. For the first observer, the question function $q_1^{\mathrm{det}}(\alpha,\lambda)$ is built as: 
\begin{equation}
    R_{1}(1,q_{1},\alpha,\lambda)+R_{1}(-1,q_{1},\alpha,\lambda)=1 \Leftrightarrow q_1^{\mathrm{det}}(\alpha,\lambda) = q_1 = 1,2,3 \text{ .}  \label{eq:questionfunction}
\end{equation}
For instance, the outcome $q_1^{\mathrm{det}}(2,4)=2$ means that the second question is picked up for the choice $\alpha =2, \lambda = 4$. (We do not know, however, which answer is attached).  Similarly, for the second observer, the function $q_2^{\mathrm{det}}(\beta,\lambda)$ is constructed.

Next, for the first observer we introduce the answer-function $a_1^{\mathrm{det}}(\alpha,\lambda)$ as: 
\begin{equation}
    R_{1}(a_1,1,\alpha,\lambda)+ R_{1}(a_1,2,\alpha,\lambda)+ R_{1}(a_1,3,\alpha,\lambda)=1 \Leftrightarrow  a_1^{\mathrm{det}}(\alpha,\lambda) =a_1 =\pm 1\text{ .}
\label{eq:answerfunction}
\end{equation}
For e.g. $\alpha=2, \lambda =5$, the outcome $a_1^{\mathrm{det}}(2,5)=1$ means that the answer is 1 (regardless of the question). For the second observer, we build $a_2^{\mathrm{det}}(\beta,\lambda)$. 
These intuitive question and answer functions allow mapping the $(\alpha,\lambda)$ and $(\beta,\lambda)$ planes into sub-regions where particular questions and answers are realized; see  Figs. \ref{fig:generalsupport} and \ref{fig:eta_support} and Sec. 4.

\subsection{Bell factorization but no measurement independence}

An immediate natural question is whether Bell factorization of
Eq.~(\ref{eq:BellLocalityIntro}) follows within this general framework.
To this end, we introduce the following conditional probabilities:
\begin{equation}
p_{1}(a_{1}|q_{1},\alpha,\lambda)
=
\frac{p_{1}(a_{1},q_{1},\alpha,\lambda)}
{p_{1}(1,q_{1},\alpha,\lambda)+p_{1}(-1,q_{1},\alpha,\lambda)}
=
\frac{R_{1}(a_{1},q_{1},\alpha,\lambda)}
{p_1(q_1,\alpha,\lambda)}
\text{ ,}
\end{equation}
where
\begin{equation}
p_1(q_1,\alpha,\lambda)
=
p_{1}(1,q_{1},\alpha,\lambda)
+
p_{1}(-1,q_{1},\alpha,\lambda)
=
R_{1}(1,q_{1},\alpha,\lambda)
+
R_{1}(-1,q_{1},\alpha,\lambda)
\text{ ,}
\label{eta1q1}
\end{equation}
is the zero--one question-support indicator that the question $q_1$ is
asked at the first location.

\begin{figure}[htbp]
\centering
\includegraphics[width=\textwidth]{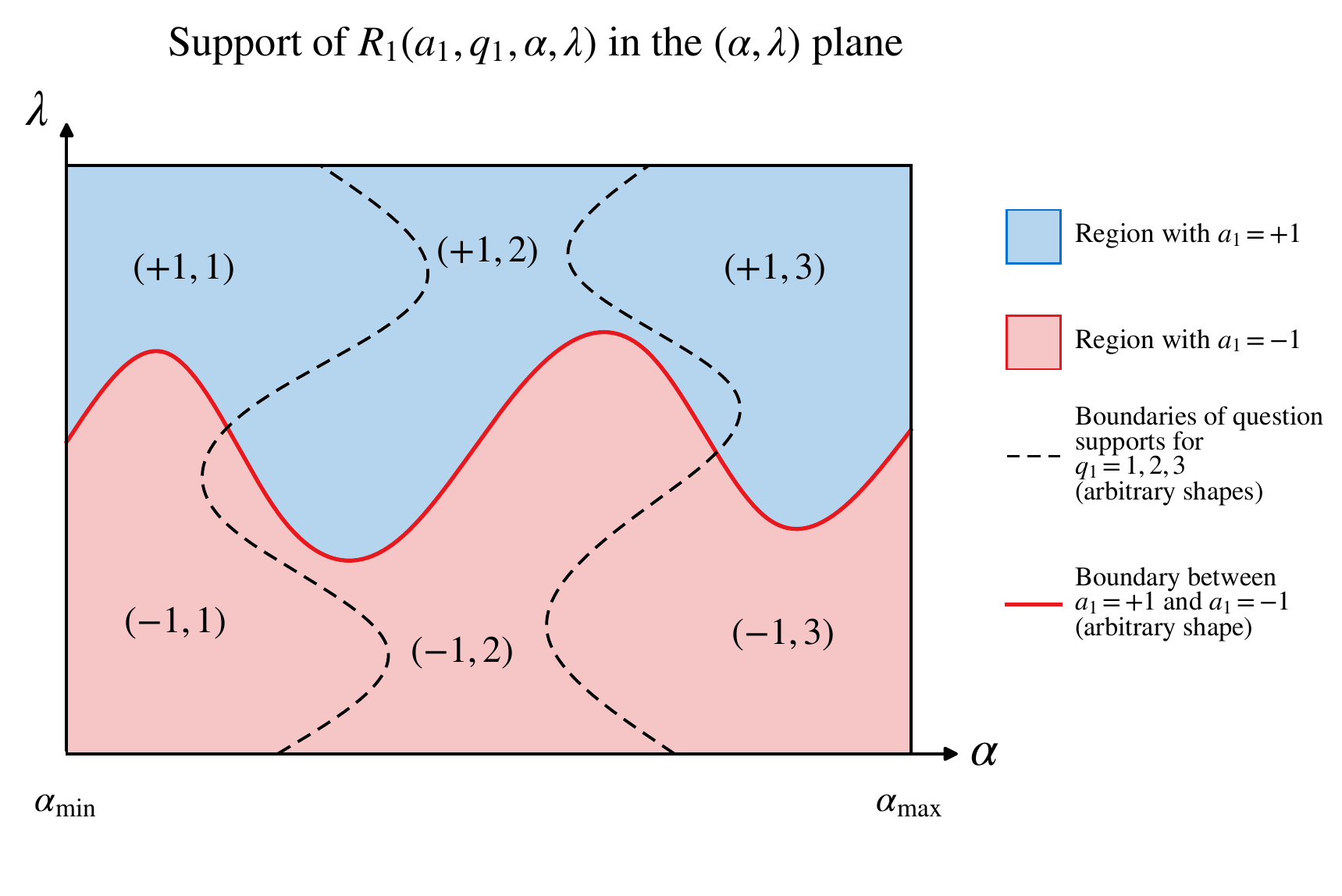}
\caption{Illustration of generic support regions of the deterministic
response functions $R_1(a_1,q_1,\alpha,\lambda)$ in the
$(\alpha,\lambda)$ plane. Each region corresponds to a definite
event $(a_1,q_1)$. The dashed black lines separate regions
associated with different questions, while the red line separates
regions associated with different answers. In general, both the
question and the answer realized at the first location depend on
$\alpha$ and $\lambda$. A particular realization in which the
question depends only on $\alpha$ is presented in
Fig.~\ref{fig:eta_support}.}
\label{fig:generalsupport}
\end{figure}

Since
$p_{1}(a_1,q_{1},\alpha,\lambda)
=
R_{1}(a_1,q_{1},\alpha,\lambda)$
is the original deterministic ontic probability, taking either the value
zero or one, the conditional probability
$p_{1}(a_{1}|q_{1},\alpha,\lambda)$ is defined only on the support of
$q_1$, namely when $p_{1}(q_{1},\alpha,\lambda)=1$. On this support,
\begin{equation}
p_{1}(a_{1}|q_{1},\alpha,\lambda)
=
p_{1}(a_{1},q_{1},\alpha,\lambda)
=
R_{1}(a_{1},q_{1},\alpha,\lambda)
\text{ .}
\end{equation}
For $p_{1}(q_{1},\alpha,\lambda)=0$, the question $q_1$ does not occur
for that microscopic state and the corresponding conditional probability
is not defined.

The overall probability that the question $q_1$ is asked results upon
integrating over the hidden labels $\alpha,\lambda$:
\begin{equation}
p_1(q_1)
=
\int d\alpha\,d\lambda\,
p_1(q_1,\alpha,\lambda)g_1(\alpha,\lambda)
=
\int_{S_{1,q_1}} d\alpha\,d\lambda\,g_1(\alpha,\lambda)
\text{ ,}
\end{equation}
where
\begin{equation}
S_{1,q_1}
=
\left\{
(\alpha,\lambda):
p_1(q_1,\alpha,\lambda)=1
\right\}
\end{equation}
is the support region in the $(\alpha,\lambda)$ plane for which the
question $q_1$ occurs. A typical illustration is presented in Fig. \ref{fig:generalsupport}.

Analogous expressions hold for the second observer:
\begin{equation}
p_{2}(a_{2}|q_{2},\beta,\lambda)
=
\frac{p_{2}(a_{2},q_{2},\beta,\lambda)}
{p_{2}(1,q_{2},\beta,\lambda)+p_{2}(-1,q_{2},\beta,\lambda)}
=
\frac{R_{2}(a_{2},q_{2},\beta,\lambda)}
{p_2(q_2,\beta,\lambda)}
\text{ ,}
\end{equation}
where
\begin{equation}
p_2(q_2,\beta,\lambda)
=
p_{2}(1,q_{2},\beta,\lambda)
+
p_{2}(-1,q_{2},\beta,\lambda)
=
R_{2}(1,q_{2},\beta,\lambda)
+
R_{2}(-1,q_{2},\beta,\lambda)
\text{ .}
\end{equation}
The conditional probability $p_{2}(a_{2}|q_{2},\beta,\lambda)$ is
therefore defined only on the support
$p_2(q_2,\beta,\lambda)=1$, where
\begin{equation}
p_2(a_2|q_2,\beta,\lambda)
=
p_2(a_2,q_2,\beta,\lambda)
=
R_2(a_2,q_2,\beta,\lambda)
\text{ .}
\end{equation}
The overall probability that $q_2$ is asked is
\begin{equation}
p_2(q_2)
=
\int d\beta\,d\lambda\,
p_2(q_2,\beta,\lambda)g_2(\beta,\lambda)
=
\int_{S_{2,q_2}} d\beta\,d\lambda\,g_2(\beta,\lambda)
\text{ ,}
\end{equation}
where
\begin{equation}
S_{2,q_2}
=
\left\{
(\beta,\lambda):
p_2(q_2,\beta,\lambda)=1
\right\} \text{ .}
\end{equation}

Next, we turn to the joint conditional probability of $a_{1}$ and $a_2$ at fixed questions and hidden labels:
\begin{align}
&  p(a_{1},a_{2}|q_{1},q_{2},\alpha,\beta,\lambda)= \frac{p(a_{1},q_{1},a_{2},q_{2},\alpha,\beta,\lambda)}{p(q_1,q_2,\alpha,\beta,\lambda)}=\nonumber \\
&  \frac{p(a_{1},q_{1},a_{2},q_{2},\alpha,\beta,\lambda)}{p(1,q_{1}%
,1,q_{2},\alpha,\beta,\lambda)+p(1,q_{1},-1,q_{2},\alpha,\beta,\lambda
)+p(-1,q_{1},1,q_{2},\alpha,\beta,\lambda)+p(-1,q_{1},-1,q_{2},\alpha
,\beta,\lambda)} \text{ .}
\end{align}
Using 
\begin{equation}
p(a_{1},q_{1},a_{2},q_{2},\alpha,\beta,\lambda)=R(a_{1},q_{1},a_{2}%
,q_{2},\alpha,\beta,\lambda)=R_{1}(a_{1},q_{1},\alpha,\lambda)R_{2}%
(a_{2},q_{2},\beta,\lambda) \text{ ,}
\end{equation}
and%
\begin{align}
& p(q_1,q_2,\alpha, \beta, \lambda)  \\& =  p(1,q_{1},1,q_{2},\alpha,\beta,\lambda)+p(1,q_{1},-1,q_{2},\alpha
,\beta,\lambda) +p(-1,q_{1},1,q_{2},\alpha,\beta,\lambda)+p(-1,q_{1},-1,q_2,\alpha
,\beta,\lambda) \nonumber \\
&  =R(1,q_{1},1,q_{2},\alpha,\beta,\lambda)+R(1,q_{1},-1,q_{2},\alpha
,\beta,\lambda) +R(-1,q_{1},1,q_{2},\alpha,\beta,\lambda)+R(-1,q_{1},-1,q_2,\alpha
,\beta,\lambda) \nonumber \\
&  =R_{1}(1,q_{1},\alpha,\lambda)R_{2}(1,q_{2},\beta,\lambda)
 +R_{1}(-1,q_{1},\alpha,\lambda)R_{2}(1,q_{2},\beta,\lambda)+R_{1}%
(1,q_{1},\alpha,\lambda)R_{2}(-1,q_{2},\beta,\lambda)\nonumber \\ &  +R_{1}%
(-1,q_{1},\alpha,\lambda)R_{2}(-1,q_{2},\beta,\lambda) =p_1(q_1,\alpha,\lambda)p_2(q_2,\beta,\lambda) \text{ ,}
\label{pippo}
\end{align}
the Bell factorization holds as:
\begin{equation}
p(a_{1},a_{2}|q_{1},q_{2},\alpha,\beta,\lambda)=p_{1}(a_{1}|q_{1}%
,\alpha,\lambda)p_{2}(a_{2}|q_{2},\beta,\lambda) \text{ ,}
\end{equation}
where, at this microscopic level, the conditioning involves the complete
hidden state $(\alpha,\beta,\lambda)$ rather than the shared variable
$\lambda$ alone. Upon defining the enlarged hidden variable
$\lambda'=(\alpha,\beta,\lambda)$,
Eq.~(\ref{eq:BellLocalityIntro}) takes the standard Bell-factorized
form with respect to $\lambda'$.

Yet, does measurement independence also hold in this general framework? 
To this end, we need to calculate the conditional probability $p(a_{1},a_{2}|q_{1},q_{2})$.

First, using Eq. (\ref{pippo}) we recast the probability of Eq.~(\ref{pq1q2}) that $q_1$ and
$q_2$ are asked as:
\begin{align}
p(q_1,q_2)
&=
\int d\alpha\,d\beta\,d\lambda\,
p(q_1,q_2,\alpha,\beta,\lambda)
g(\alpha,\beta,\lambda)=
\int d\alpha\,d\beta\,d\lambda\,
p_1(q_1,\alpha,\lambda)
p_2(q_2,\beta,\lambda)
g(\alpha,\beta,\lambda)
\nonumber\\
&=
\int d\lambda
\int_{S_{1,q_1}(\lambda)} d\alpha
\int_{S_{2,q_2}(\lambda)} d\beta\,
g(\alpha,\beta,\lambda)
\text{ .}
\end{align}
In the second row, we use that the microscopic question-selection functions
$p_1(q_1,\alpha,\lambda)$ and $p_2(q_2,\beta,\lambda)$ are zero--one
indicators of their respective support regions, thus leading to: 
\begin{equation}
S_{1,q_1}(\lambda)
=
\left\{
\alpha:\,
p_1(q_1,\alpha,\lambda)=1
\right\} \text{ , }
S_{2,q_2}(\lambda)
=
\left\{
\beta:\,
p_2(q_2,\beta,\lambda)=1
\right\} \text{ .}
\end{equation}

A straightforward explicit
evaluation leads to:
\begin{align}
&  p(a_{1},a_{2}|q_{1},q_{2})   = \frac{p(a_1,q_1,a_2,q_2)}{p(q_1,q_2)} \\ &=\frac{p(a_{1},q_{1},a_{2},q_{2})}{p(1,q_{1},1,q_{2})+p(1,q_{1}%
,-1,q_{2})+p(-1,q_{1},1,q_{2})+p(-1,q_{1},-1,q_{2})} \nonumber \\
&  =\frac{\int d\alpha d\beta d\lambda R(a_{1},q_{1},a_{2},q_{2},\alpha,\beta,\lambda) g(\alpha, \beta , \lambda) }{p(q_1,q_2)} 
 =\frac{\int d\alpha d\beta d\lambda R_{1}(a_{1},q_{1},\alpha,\lambda
)R_{2}(a_{2},q_{2},\beta,\lambda)g(\alpha,\beta,\lambda)}{p(q_1,q_2)} \nonumber \\
&  =\int d\alpha d\beta d\lambda p_{1}(a_{1}|q_{1},\alpha,\lambda)p_{2}%
(a_{2}|q_{2},\beta,\lambda)\frac{p_1(q_1,\alpha,\lambda)p_2(q_2,\beta,\lambda)}{p(q_1,q_2)}g(\alpha,\beta,\lambda) \nonumber \\
&  = \int d\alpha d\beta d\lambda p_{1}(a_{1}|q_{1},\alpha,\lambda)p_{2}%
(a_{2}|q_{2},\beta,\lambda)\rho(\alpha,\beta,\lambda|q_{1},q_{2})
\end{align}
where the question-conditioned hidden-state distribution
\begin{equation}
\boxed{\rho(\alpha,\beta,\lambda|q_{1},q_{2})=\frac{p_1(q_1,\alpha,\lambda)
p_2(q_2,\beta,\lambda)}{p(q_1,q_2)}g(\alpha
,\beta,\lambda) }
\label{rhofull}
\end{equation}
depends, in general, on the questions $q_{1},q_{2}.$ This is expected: measurement independence is not always realized and superdeterministic correlations (thus, beyond the Bell inequalities following from Eq. (\ref{eq:BellFormIntro})) become
possible.

Before proceeding, it is instructive to pause and reflect on the meaning
of Eq.~(\ref{rhofull}). This expression gives the distribution of the
hidden labels conditioned on the questions that occur. It is expressed
entirely in terms of the ontic fundamental response functions
$R_1(a_1,q_1,\alpha,\lambda)$ and
$R_2(a_2,q_2,\beta,\lambda)$, together with the ensemble probability
distribution $g(\alpha,\beta,\lambda)$. These three quantities therefore
fully specify the deterministic description. Explicitly, inserting the explicit expressions for the question-selection
probabilities and for $p(q_1,q_2)$ into Eq.~(\ref{rhofull}), we obtain
\begin{equation}
\rho(\alpha,\beta,\lambda|q_1,q_2)
=
\frac{
g(\alpha,\beta,\lambda)
\sum_{a_1,a_2} R_1(a_1,q_1,\alpha,\lambda) R_2(a_2,q_2,\beta,\lambda)
}{
\int d\alpha'\,d\beta'\,d\lambda'\,
g(\alpha',\beta',\lambda')
\sum_{a_1,a_2} R_1(a_1,q_1,\alpha',\lambda') R_2(a_2,q_2,\beta',\lambda')
}
\text{ .}
\end{equation}
Here, the sums extend over $a_1,a_2=\pm1$. 

In other words,
$\rho(\alpha,\beta,\lambda|q_1,q_2)$ is obtained by reweighting the
underlying ensemble distribution $g(\alpha,\beta,\lambda)$ with the
microscopic question-selection functions
$p_1(q_1,\alpha,\lambda)$ and
$p_2(q_2,\beta,\lambda)$, and normalizing by the total probability
$p(q_1,q_2)$. Hence, in general,
$\rho(\alpha,\beta,\lambda|q_1,q_2)$ differs from
$g(\alpha,\beta,\lambda)$ because conditioning on the questions selects
a particular subensemble of the underlying deterministic ensemble.

Can one obtain measurement independence of Eq.~(\ref{eq:MIIntro})?
Indeed, a trivial realization of measurement independence is easily
obtained by choosing $p_1(q_1,\alpha,\lambda)$ and
$p_2(q_2,\beta,\lambda)$ to be independent of the hidden labels.
This implies that at each site only one question occurs all the time.
For instance, at Alice's location question 1 is asked at each run
($p_1(1,\alpha,\lambda)=1$ and
$p_1(2,\alpha,\lambda)=p_1(3,\alpha,\lambda)=0$),
and at Bob's location question 3
($p_2(3,\beta,\lambda)=1$ and
$p_2(1,\beta,\lambda)=p_2(2,\beta,\lambda)=0$).
In this case, $\rho(\alpha,\beta,\lambda|1,3)=g(\alpha,\beta,\lambda)$,
while the conditional distribution is undefined for all other pairs
of questions. Clearly, this situation is of no practical interest
for Bell tests. In the next section, we show how to obtain a
nontrivial recovery of measurement independence and thus of the
usual Bell framework.

\section{Recovering measurement independence within a deterministic setup}

Let us assume that the probability density of the three hidden variables factorizes as:
\begin{equation}
g(\alpha,\beta,\lambda)=A(\alpha)B(\beta)\Lambda(\lambda) \text{ with} \int d\alpha A(\alpha) = \int d\beta B(\beta)= \int d\lambda \Lambda ( \lambda) =1 \text{ .}
\label{fact}
\end{equation}
The meaning of this factorization is quite intuitive: each hidden
variable has its own probability distribution, independent of the
others. In the pendulum illustration of Fig.~\ref{fig:hiddenvariables},
this means that their initial positions are statistically independent.
This factorization is an additional simplifying assumption. By itself
it is neither necessary nor sufficient for measurement independence,
but it provides a particularly natural route to recovering it.

Note that such a factorization may also arise effectively upon
averaging over the many additional degrees of freedom not explicitly
considered, at least to a good approximation. In this sense, effective
independence of the variables may emerge even within a fully
deterministic description; see also the discussion in
Ref.~\cite{Ciepielewski:2020lav}.

We now define the probability $p_1(a_1,q_1,\lambda)$ that,
for a given $\lambda$, the event $E_1=(a_1,q_1)$ takes place.
Under the factorization assumption of Eq.~(\ref{fact}), it is
obtained by integrating over $\alpha$ with the distribution
$A(\alpha)$:
\begin{equation}
p_{1}(a_{1},q_{1},\lambda)=\int d\alpha A(\alpha)p_{1}(a_{1},q_{1}%
,\alpha,\lambda)=\int d\alpha A(\alpha)R_{1}(a_{1},q_{1},\alpha,\lambda) \text{ .}
\end{equation}
It then follows that the related conditional probability is:
\begin{equation}
p_{1}(a_{1}|q_{1},\lambda)=\frac{p_{1}(a_{1},q_{1},\lambda)}{p_{1}%
(1,q_{1},\lambda)+p_{1}(-1,q_{1},\lambda)} = \frac{p_{1}(a_{1}%
,q_{1},\lambda)}{p_1(q_1,\lambda)}  = \frac{\int d \alpha A(\alpha)R_1(a_1,q_1,\alpha,\lambda)}{p_1(q_1,\lambda)}\text{ ,}
\end{equation}
where we define the the question-selection probability at fixed $\lambda$  as
\begin{equation}
p_1(q_1,\lambda)=p_{1}(1,q_{1},\lambda)+p_{1}(-1,q_{1},\lambda) \text{ .}
\end{equation}
Note, in terms of the previously introduced $p_1(q_1,\alpha,\lambda)$ in Eq. (\ref{eta1q1})  we have:
\begin{equation}
    p_1(q_1,\lambda)=\int d\alpha A(\alpha) p_1(q_1,\alpha,\lambda) = \int d\alpha A(\alpha) [R_1(1,q_1,\alpha,\lambda)+R_1(-1,q_1,\alpha,\lambda)] \text{ .}
    \label{eta1q1alphalambda}
\end{equation} 
The total probability that the question $q_1$ is posed reads: 
\begin{equation}
p_1(q_1)=\int d\lambda p_1(q_1,\lambda) \Lambda(\lambda) \text{ .} 
\end{equation}
Analogous expressions hold for the second observer, leading to:
\begin{equation}
p_{2}(a_{2}|q_{2},\lambda)=\frac{p_{2}(a_{2}%
,q_{2},\lambda)}{p_2(q_2,\lambda)} \text{ , } p_2(q_2,\lambda)=\int d\beta B(\beta) p_2(q_2,\beta,\lambda) \text{ . }
\end{equation}
We refer again to Appendix~\ref{app:probability_dictionary} for a presentation of all probability functions, also in the factorized case. 

As expected from the general case of Sec. 2.4, the Bell factorization of Eq. (\ref{eq:BellLocalityIntro}) holds w.r.t. the hidden variable $\lambda$: 
\begin{equation}
p(a_{1},a_{2}|q_{1},q_{2},\lambda) =\frac{p_{1}(a_{1},q_{1},\lambda)p_{2}(a_{2},q_{2},\lambda)}{p_1(q_1,\lambda)p_2(q_2,\lambda)} =p_{1}(a_{1}|q_{1},\lambda)p_{2}(a_{2}%
|q_{2},\lambda)     
\text{ . } \label{bellfactmiddle}
\end{equation}
Namely, starting with the basic decomposition
\begin{align}
&p(a_{1},a_{2}|q_{1},q_{2},\lambda)  =\frac{p(a_{1},q_{1},a_{2},q_{2},\lambda)}{p(q_1,q_2,\lambda)}  \nonumber \\&=\frac{p(a_{1},q_{1},a_{2},q_{2},\lambda)}{p(1,q_{1},1,q_{2},\lambda
)+p(1,q_{1},-1,q_{2},\lambda)+p(-1,q_{1},1,q_{2},\lambda)+p(-1,q_{1}%
,-1,q_{2},\lambda)}  \text{ , }
\label{factlambda}
\end{align}
we evaluate the numerator and denominator separately. 
Thanks to the factorization of Eq. (\ref{fact}), the numerator reads: 
\begin{align}
& p(a_{1},q_{1},a_{2},q_{2},\lambda)    =\int d\alpha d\beta R(a_{1}%
,q_{1},a_{2},q_{2},\alpha,\beta,\lambda)A(\alpha)B(\beta) \nonumber\\
&  =\int d\alpha d\beta R_{1}(a_{1},q_{1},\alpha,\lambda)R_{2}(a_{2}%
,q_{2},\beta,\lambda)A(\alpha)B(\beta) \nonumber \\
&  =\int d\alpha R_{1}(a_{1},q_{1},\alpha,\lambda)A(\alpha)\int d\beta
R_{2}(a_{2},q_{2},\beta,\lambda)B(\beta) \nonumber \\
&  =p_{1}(a_{1},q_{1},\lambda)p_{2}(a_{2},q_{2},\lambda) \text{ .}
\end{align}
Moreover, the denominator of Eq. (\ref{factlambda}) takes the form:%
\begin{align}
&  p(q_1,q_2,\lambda) = p(1,q_{1},1,q_{2},\lambda)+p(1,q_{1},-1,q_{2},\lambda)+p(-1,q_{1}%
,1,q_{2},\lambda)+p(-1,q_{1},-1,q_{2},\lambda) = \nonumber \\
&  p_{1}(1,q_{1},\lambda)p_{2}(1,q_{2},\lambda)+p_{1}(1,q_{1},\lambda
)p_{2}(-1,q_{2},\lambda) +p_{1}(-1,q_{1},\lambda)p_{2}(1,q_{2},\lambda)+p_{1}(-1,q_{1},\lambda
)p_{2}(-1,q_{2},\lambda) \nonumber \\
&  =p_{1}(1,q_{1},\lambda)\left[  p_{2}(1,q_{2},\lambda)+p_{2}(-1,q_{2}%
,\lambda)\right]  +p_{1}(-1,q_{1},\lambda)\left[  p_{2}(1,q_{2},\lambda
)+p_{2}(-1,q_{2},\lambda)\right] \nonumber \\
&  =p_{1}(1,q_{1},\lambda)p_2(q_2,\lambda)+p_{1}(-1,q_{1},\lambda
)p_2(q_2,\lambda)=p_1(q_1,\lambda)p_2(q_2,\lambda) \text { .}
\end{align}
Putting these results together, we get the Bell local requirement of Eq. (\ref{bellfactmiddle}) (already introduced in Eq. (\ref{eq:BellLocalityIntro})).

We now turn to the conditional probability of the answers given the questions:
\begin{align}
p(a_{1},a_{2}|q_{1},q_{2}) 
&  =\frac{p(a_{1},q_{1},a_{2},q_{2})}{p(1,q_{1},1,q_{2})+p(1,q_{1}%
,-1,q_{2})+p(-1,q_{1},1,q_{2})+p(-1,q_{1},-1,q_{2})}  \nonumber \\
&  =\frac{\int d\lambda \Lambda(\lambda) p(a_{1},q_{1},a_{2},q_{2},\lambda)}{p(q_1,q_2)} 
  =\frac{\int d\lambda \Lambda(\lambda) p_{1}(a_{1},q_{1},\lambda)p_{2}(a_{2}%
,q_{2},\lambda)}{p(q_1,q_2)}  \nonumber \\
&  =\int d\lambda \frac{p_1(q_1,\lambda)p_2(q_2,\lambda)}{p(q_1,q_2)} \Lambda(\lambda) p_{1}(a_{1}|q_{1},\lambda)p_{2}(a_{2}|q_{2},\lambda
)%
  \nonumber \\ & = \int d\lambda \rho(\lambda|q_{1},q_{2}) p_{1}(a_{1}|q_{1},\lambda)p_{2}(a_{2}|q_{2}%
,\lambda) \text{ ,}
\end{align}
with the question-conditioned distribution
\begin{equation}
\boxed{\rho(\lambda|q_{1},q_{2})=\frac{p_1(q_1,\lambda)p_2
(q_2,\lambda)}{p(q_1,q_2)}\Lambda(\lambda)
= \frac{p_1(q_1,\lambda)p_2
(q_2,\lambda)}{\int d\lambda p_1(q_1,\lambda) p_2(q_2,\lambda)  \Lambda (\lambda)} \Lambda (\lambda) \text{ .} }
\end{equation}
Thus, also in this factorized case, the conditional distribution of the
shared hidden variable $\lambda$ generally depends on the
questions/settings $q_1$ and $q_2$. Measurement independence is
therefore \textit{not} guaranteed. Notice that
$\rho(\lambda|q_1,q_2)$ is still determined entirely by the ontic
response functions $R_1$ and $R_2$, together with the three ensemble
probability distributions $A(\alpha)$, $B(\beta)$, and
$\Lambda(\lambda)$. Explicitly:
\begin{equation}
\rho(\lambda|q_1,q_2)
=
\frac{
\int d\alpha\,d\beta\,
A(\alpha)B(\beta)
\sum_{a_1,a_2} R_1(a_1,q_1,\alpha,\lambda) R_2(a_2,q_2,\beta,\lambda)
}{
\int d\alpha\,d\beta\,d\lambda'\,
A(\alpha)B(\beta)\Lambda(\lambda')
\sum_{a_1,a_2} R_1(a_1,q_1,\alpha,\lambda') R_2(a_2,q_2,\beta,\lambda')
}
\Lambda(\lambda)
\text{ .}
\end{equation}

A natural question now arises: under which conditions can measurement
independence be recovered within our deterministic framework?

Indeed, Eq.~(\ref{fact}) shows that measurement
independence is naturally \textit{recovered} when the question-selection
probabilities are independent of the shared variable $\lambda$:
\begin{equation}
\boxed{
p_1(q_1,\lambda)=p_1(q_1)
\quad\text{and}\quad
p_2(q_2,\lambda)=p_2(q_2)
\quad\Longrightarrow\quad
\rho(\lambda|q_1,q_2)=\rho(\lambda)=\Lambda(\lambda)
\text{ .}
}
\label{statqind}
\end{equation}
This condition means that, after averaging over the local resources
$\alpha$ and $\beta$, the probability for the occurrence of a given
question does not depend on the shared variable $\lambda$. We refer to
this property as \textit{statistical question-selection independence}.
In fact:
\begin{align}
\rho(\lambda|q_1,q_2)
=
\frac{
p_1(q_1,\lambda)p_2(q_2,\lambda)
}{
\int d\lambda\,
p_1(q_1,\lambda)p_2(q_2,\lambda)\Lambda(\lambda)
}
\Lambda(\lambda)
\nonumber=
\frac{
p_1(q_1)p_2(q_2)
}{
p_1(q_1)p_2(q_2)
\int d\lambda\,\Lambda(\lambda)
}
\Lambda(\lambda)
=
\Lambda(\lambda)
\text{ ,}
\end{align}
where we used that in this case
$p(q_1,q_2)
=
\int d\lambda\,
\Lambda(\lambda)
p_1(q_1,\lambda)p_2(q_2,\lambda)=p_1(q_1)p_2(q_2)$.

For the joint conditional probability, statistical question-selection
independence then gives
\begin{equation}
p(a_1,a_2|q_1,q_2)
=
\int d\lambda\,
p_1(a_1|q_1,\lambda)
p_2(a_2|q_2,\lambda)
\Lambda(\lambda)
\text{ ,}
\end{equation}
which coincides with Eq. (\ref{eq:BellFormIntro}).
Thus, the usual Bell
inequalities follow in this deterministic setup.

At the end of this section, we introduce the stronger notion of \textit{microscopic
independence}, meaning that, for a given local resource,
the question that is realized does not depend on the shared variable
$\lambda$. At the microscopic level, the question-selection
function
\begin{equation}
p_1(q_1,\alpha,\lambda)
=
R_1(1,q_1,\alpha,\lambda)
+
R_1(-1,q_1,\alpha,\lambda)
\end{equation}
takes only the values zero and one. In particular,
\begin{equation}
p_1(q_1,\alpha,\lambda)=1
\quad\Longleftrightarrow\quad
q_1^{\mathrm{det}}(\alpha,\lambda)=q_1
\text{ .}
\end{equation}
Therefore, microscopic independence can be expressed equivalently in
two ways:
\begin{equation}
\boxed{
\begin{aligned}
p_1(q_1,\alpha,\lambda)=p_1(q_1,\alpha)
\quad \forall q_1
&\quad\Longleftrightarrow\quad
q_1^{\mathrm{det}}(\alpha,\lambda)
=
q_1^{\mathrm{det}}(\alpha),
\\
p_2(q_2,\beta,\lambda)=p_2(q_2,\beta)
\quad \forall q_2
&\quad\Longleftrightarrow\quad
q_2^{\mathrm{det}}(\beta,\lambda)
=
q_2^{\mathrm{det}}(\beta).
\end{aligned}
}
\label{eq:microind}
\end{equation}

\begin{figure}[ht]
\centering
\includegraphics[width=0.95\textwidth]{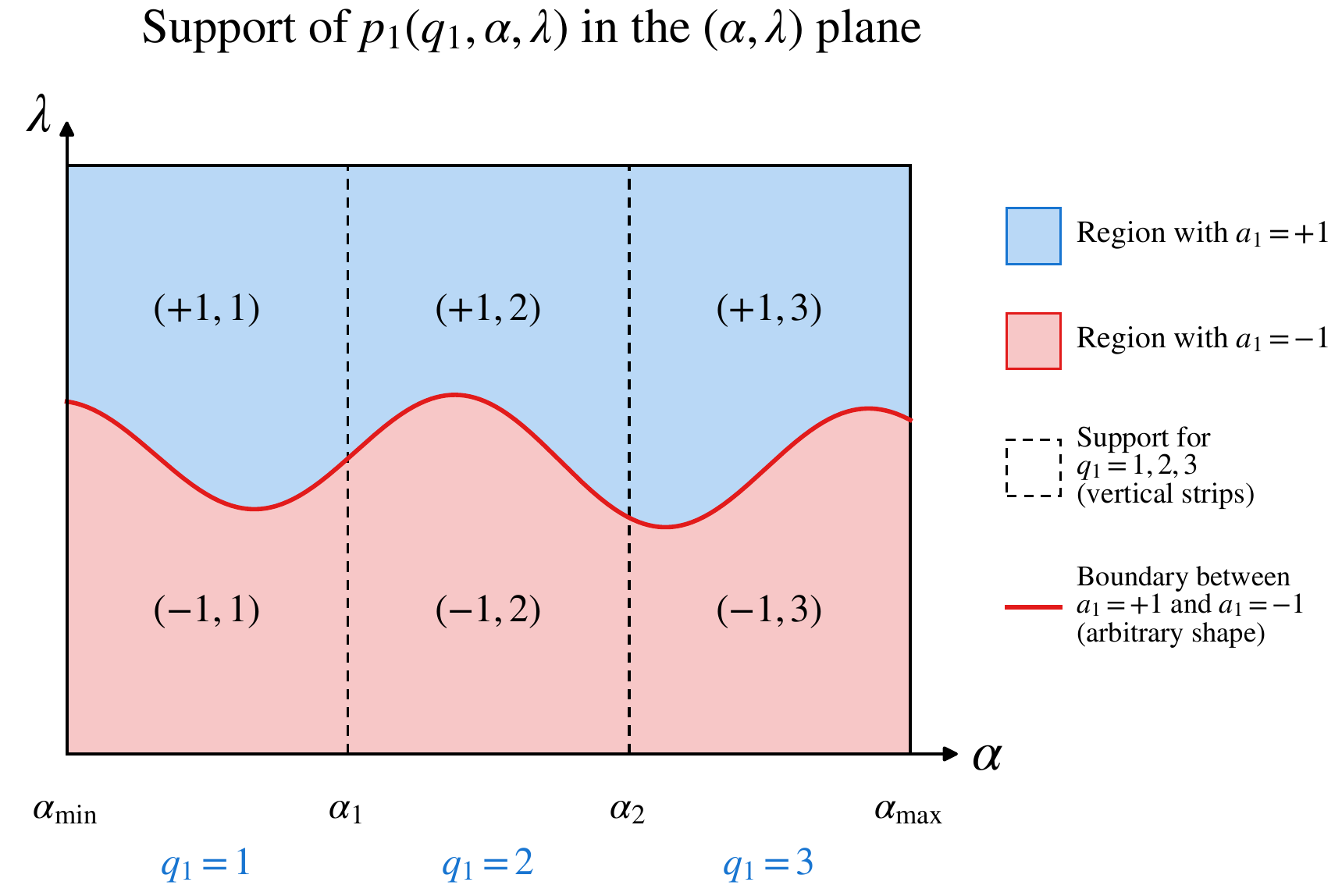}
\caption{Illustration of the support of the question-selection function
$p_1(q_1,\alpha,\lambda)
=R_1(1,q_1,\alpha,\lambda)+R_1(-1,q_1,\alpha,\lambda)$
in the $(\alpha,\lambda)$ plane. The three questions $q_1=1,2,3$
occupy vertical strips, so that the occurrence of a given question
depends only on $\alpha$ and not on $\lambda$. Consequently, after
integration over $\alpha$, the probability $p_1(q_1,\lambda)$ is
independent of $\lambda$, yielding
$p_1(q_1,\lambda)=p_1(q_1)$. Within each strip, however, the
subdivision between the outcomes $a_1=+1$ and $a_1=-1$ may depend
arbitrarily on $\lambda$.}
\label{fig:eta_support}
\end{figure}
Within the factorized framework of Eq.~(\ref{fact}), microscopic
independence implies statistical question-selection independence of Eq. (\ref{statqind}):
\begin{align}
p_1(q_1,\lambda)=
\int d\alpha\,A(\alpha)\,
p_1(q_1,\alpha,\lambda)
\nonumber=
\int d\alpha\,A(\alpha)\,
p_1(q_1,\alpha)
=
p_1(q_1)
\text{ ,}
\end{align}
and analogously,
\begin{equation}
p_2(q_2,\lambda)=p_2(q_2)\text{ .}
\end{equation}
Hence, microscopic independence in Eq.~(\ref{eq:microind})
provides a sufficient microscopic realization of the statistical
condition in Eq.~(\ref{statqind}). Within the factorized framework,
we can summarize the situation as follows:
\begin{equation}
\boxed{
\begin{gathered}
\text{Microscopic independence}
\\ \Downarrow \\
\text{Statistical question-selection independence}
\\ \Downarrow \\
\text{Measurement independence}
\end{gathered}
}
\end{equation}
The converse implication does not hold in general. Statistical
question-selection independence,
\begin{equation}
p_i(q_i,\lambda)=p_i(q_i),
\end{equation}
may arise even when the microscopic question-selection rule depends
explicitly on $\lambda$, because this dependence may disappear after
averaging over the local resources. An explicit realization of this
possibility will be presented in case~3 of Sec.~4.2.2.

A clear realization of microscopic independence is shown in
Fig.~\ref{fig:eta_support}. There the question-support regions in the
$(\alpha,\lambda)$ plane are vertical strips and therefore do not
depend on $\lambda$. For observer~1, one has microscopic independence as
\begin{equation} p_1(q_1,\alpha,\lambda)=p_1(q_1,\alpha)=\theta(\alpha - \alpha_{q_1-1})\theta(\alpha_{q_1}-\alpha ) \text { , }
\end{equation}
where $\theta$ denotes the Heaviside step function.
Boundary points are assigned to exactly one neighbouring
question region; this choice does not affect the integrals
for the continuous ensemble considered here. Of course, this case fulfills statistical question-selection independence: 
\begin{equation}
p_1(q_1,\lambda)
=
\int_{\alpha_{q_1-1}}^{\alpha_{q_1}}
d\alpha\,A(\alpha)
=
p_1(q_1)
=
\mathrm{const.}
\end{equation}
We have thus shown how measurement independence can naturally
emerge within a fully deterministic framework. In the next
section, we investigate what happens when this independence
is abandoned.

\section{Beyond measurement independence}
In this section we discuss the consequences of abandoning measurement independence. First, we consider the famous CHSH setup \cite{Clauser:1969ny}, then the tetrahedron construction of Refs. \cite{Gazdzicki:2026grg,Giacosa:2026yux}. In both cases, we present concrete deterministic models in which the hidden variable $\lambda$ takes few discrete values. Finally, a discussion about the lesson learned from these models is presented. 

\subsection{The CHSH setup and related (super)deterministic approach}

\subsubsection{Brief recall of CHSH}

Let observer $1\equiv$Alice and observer $2\equiv$Bob choose between two questions/settings ($q_1,q_2=1,2$). The corresponding answers/outcomes are $a_{1},a_{2}=\pm1$. We define the correlators
\begin{equation}
E_{q_1q_2}=\langle a_{1}a_{2}\rangle_{q_1q_2} \text{ ,}
\label{echsh}
\end{equation}
where the subscripts specify the pair of questions being asked. To be clear, let us make a concrete example. We isolate a series of $N$ runs where, at location 1, question 1 is posed, and at location 2, question 2. We group the answers as strings of $N$ numbers, say $(1,-1,...,1)$ for location 1, and $(-1,1,...,1)$ at location 2. Then, $E_{12}$ is evaluated as
\begin{equation}
    E_{12}=\frac{1\cdot(-1)+(-1)\cdot1+...+1 \cdot 1}{N} \text{ ,}
\end{equation}
for a large $N$.

\begin{figure}[ht]
\centering
\includegraphics[width=0.95\textwidth]{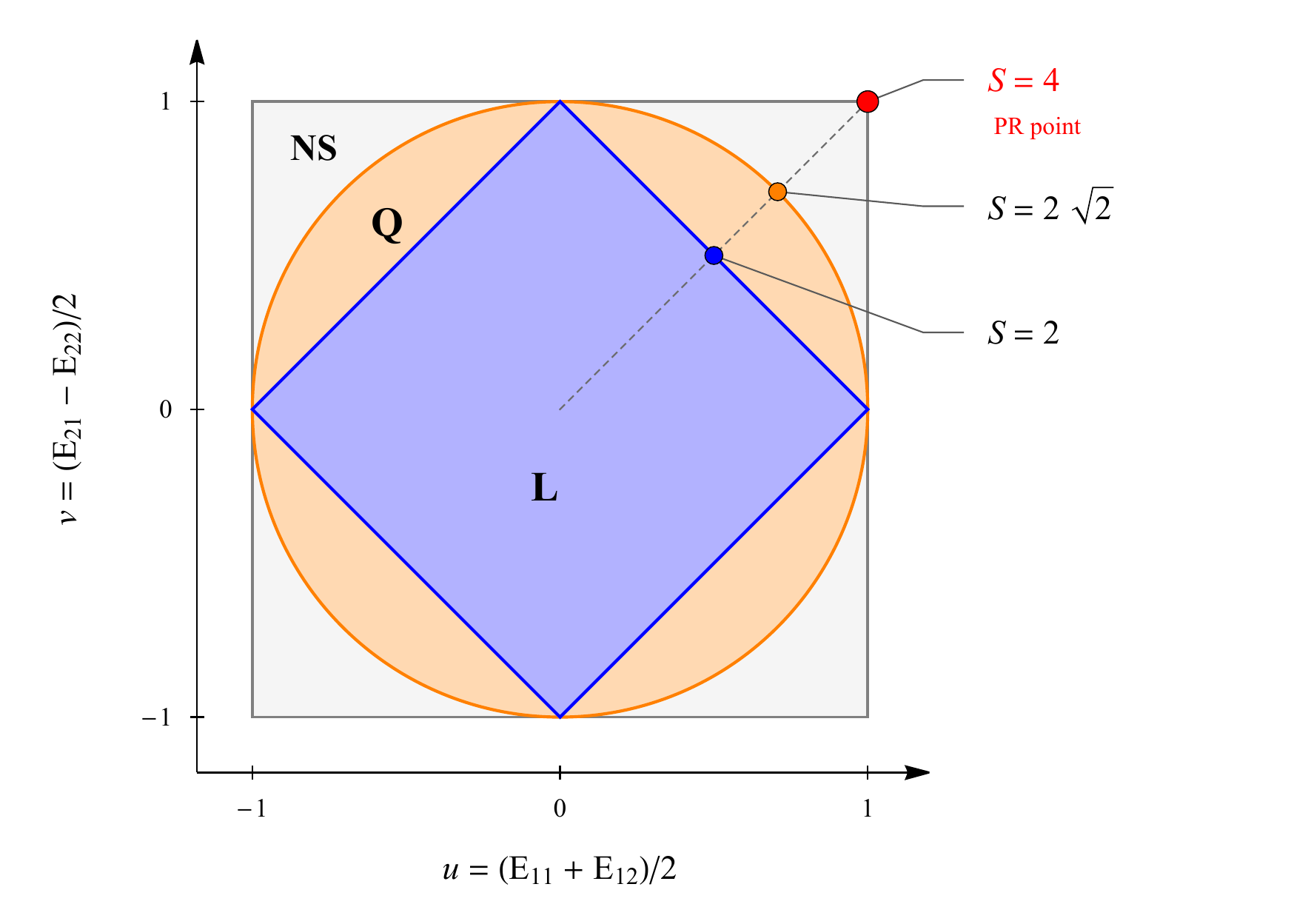}
\caption{Two-dimensional projection of the CHSH correlation space onto
$ u=(E_{11}+E_{12})/2 \text{ and }
v= (E_{21}-E_{22})/2$ . 
The blue diamond, orange disk, and gray square represent the Bell-local,
quantum, and no-signalling sets, respectively. They are characterized by
$|u|+|v|\leq 1$, $u^{2}+v^{2}\leq 1$, and $|u|\leq 1$, $|v|\leq 1$.
Since $S=2(u+v)$, the marked points on the diagonal correspond to the
values $S=2$, $S=2\sqrt{2}$, and $S=4$. 
}
\label{fig:chsh}
\end{figure}

The famous CHSH combination is defined as:
\begin{equation}
S=E_{11}+E_{12}+E_{21}-E_{22} \text{ .}
\end{equation}
Three results are well known: (i) for local models with measurement independence, denoted as $\mathcal{L}$, the inequality $|S_{\mathcal{L}}| \leq2$ holds.
This is a typical Bell inequality that we shall reproduce below. Quantum mechanics, called $\mathcal{Q}$, implies $|S_{\mathcal{Q}}| \leq 2\sqrt{2}$:  there are points that a quantum system may reach but a local one cannot. Finally, no-signalling, denoted with $\mathcal{NS}$, requires the observed marginal distribution at
either station to be independent of the setting at the remote station;
see Appendix~A. For the correlator, $|S_{\mathcal{NS}}| \leq 4$ holds.
The general hierarchy 
\begin{equation}
     \mathcal{L}
 \subseteq
 \mathcal{Q}
 \subseteq
 \mathcal{NS}
\end{equation}
is satisfied \cite{Brunner:2013est}.
The CHSH case is also depicted in Fig. \ref{fig:chsh} in the plane of the the variables $u=(E_{11}+E_{12})/2$ and $v=(E_{21}-E_{22})/2$, for which $S=2(u+v)$.

We now study this system within our approach using the factorization of Eq. (\ref{fact}). At given
$\lambda$, the local resources $\alpha$ and $\beta$ can be averaged
out. It is therefore useful
to define the conditional mean answer
\begin{equation}
\overline{a}_{1,q_1}(\lambda) = \sum_{a_{1}=\pm1}a_{1}p_{1}(a_{1}|q_1,\lambda) =
p_{1}(+1|q_1,\lambda)-p_{1}(-1|q_1,\lambda) \text{ .}
\end{equation}
This quantity has a direct interpretation
in terms of the microscopic deterministic answer function: for a given question $q_1$, one averages
$a_1^{\mathrm{det}}(\alpha,\lambda)$ defined in Eq. (\ref{eq:answerfunction}) over those values of $\alpha$ for which
the question $q_1$ actually occurs:
\begin{equation}
\overline{a}_{1,q_1}(\lambda)
=\frac{1}{p_1(q_1,\lambda)}
\int d\alpha\,A(\alpha)\,
a_1^{\mathrm{det}}(\alpha,\lambda)
p_1(q_1,\alpha, \lambda ) \text{ .}
\end{equation}
Equivalently, using Eq. (\ref{eta1q1alphalambda}) and Eq. (\ref{eq:answerfunction}): 
\begin{equation}
\overline{a}_{1,q_1}(\lambda)
=
\frac{1}{p_1(q_1,\lambda)}
\int d\alpha\,A(\alpha)
\left[
R_1(1,q_1,\alpha,\lambda)
-
R_1(-1,q_1,\alpha,\lambda)
\right] \text{ .}
\end{equation}

The analogous expression for observer 2 is:
\begin{equation}
\overline{a}_{2,q_2}(\lambda)
=\sum_{a_{2}=\pm1}a_{2}p_{2}(a_{2}|q_2,\lambda)=
\frac{1}{p_2(q_2,\lambda)}
\int d\beta\,B(\beta)
\left[
R_2(1,q_2,\beta,\lambda)
-
R_2(-1,q_2,\beta,\lambda)
\right]  \text{ .}
\end{equation}

These conditional means are defined wherever $p_i(q_i,\lambda)>0$.
Where this probability vanishes, their values may be assigned
arbitrarily in $[-1,1]$, since the corresponding states have zero
weight in every conditional average involving that question.

Putting all elements together, Eq.~(\ref{echsh}) can therefore be written as an average over the question-conditioned distribution:
\begin{equation}
E_{q_1 q_2} = \int d\lambda\, \rho(\lambda|q_1,q_2) \overline{a}_{1,q_1}(\lambda)
\overline{a}_{2,q_2}(\lambda) \text{ .}
\label{eq:Eij-general}%
\end{equation}
If measurement independence holds, $\rho(\lambda|q_1,q_2)=\Lambda(\lambda)$
for every pair of questions $(q_1,q_2)$, we obtain
\begin{equation}
E_{q_1 q_2} = \int d\lambda\, \Lambda(\lambda) \overline{a}_{1,q_1}(\lambda)
\overline{a}_{2,q_2}(\lambda) \text{ ,} \label{eq:Eij-MI}%
\end{equation}
implying that: 
\begin{equation}
S= \int d\lambda\,\Lambda(\lambda) \left[  \overline{a}_{1,1} (\lambda)\left(
\overline{a}_{2,1}(\lambda)+\overline{a}_{2,2} (\lambda) \right)  + \overline{a}_{1,2}(\lambda) \left(
\overline{a}_{2,1}(\lambda)-\overline{a}_{2,2}(\lambda) \right)  \right]\text{ . }
\end{equation}
Since $-1 \leq \overline{a}_{i,q_i}(\lambda) \leq 1$ , the
expression in square brackets has absolute value not larger than $2$. Thus, we reproduce the well-known CHSH Bell-inequality
$|S_{\mathcal{L}}|\leq2 $. 

If measurement independence does not hold, Eq.~(\ref{eq:Eij-general}) still
holds, but the four correlations are in general evaluated with four different
distributions $\rho(\lambda|q_1, q_2)$. They can therefore no longer be combined
into a single integral with a common weight, and the usual CHSH derivation leading to $|S_{\mathcal{L}}|\leq2$
does not apply. With unrestricted measurement dependence, one may obtain any value $|S|\leq4$, including Bell-nonlocal quantum
values as well as post-quantum ones;  see the model(s) below.

\subsubsection{An explicit (super)deterministic model for CHSH}

It is useful to make the effect of measurement dependence explicit
through a simple deterministic construction. Let the shared variable
take four values,
$\lambda=1,2,3,4$ with 
$\Lambda(\lambda)=1/4$, and
let the local resources $\alpha$ and $\beta$ be uniformly
distributed in the interval $[0,1]$,
$A(\alpha)=B(\beta)=1$ with $0\leq\alpha,\beta\leq1$.
Then, we introduce a parameter
$1/2\leq s\leq1$ 
and define the four thresholds for observer 1 as
\begin{equation}
u_\lambda \equiv (u_1,u_2,u_3,u_4)=(s,s,1-s,1-s) \text{ ,}
\end{equation}
where the entries correspond to $\lambda=1,2,3,4$, respectively. For a given value of $\lambda$, at the location of observer 1 the
question $1$ is posed  when
$0\leq\alpha<u_\lambda$
and question $2$ when
$u_\lambda\leq\alpha\leq1$.

For observer 2 we analogously introduce
\begin{equation}
v_\lambda\equiv (v_1,v_2,v_3,v_4) =(s,1-s,s,1-s) \text{ ,}
\end{equation}
such that question $1$ occurs for
$0\leq\beta<v_\lambda$,
and question $2$ otherwise.  Equivalently, the deterministic question-selection functions are
\begin{equation}
q_1^{\mathrm{det}}(\alpha,\lambda)
=
\begin{cases}
1, & 0\leq \alpha<u_\lambda,\\
2, & u_\lambda\leq \alpha\leq1,
\end{cases}
\qquad
q_2^{\mathrm{det}}(\beta,\lambda)
=
\begin{cases}
1, & 0\leq \beta<v_\lambda,\\
2, & v_\lambda\leq \beta\leq1.
\end{cases}
\end{equation}
Thus, at fixed $(\alpha,\beta,\lambda)$ the two questions are completely determined.

\begin{figure}[ht]
\centering
\includegraphics[width=\textwidth]{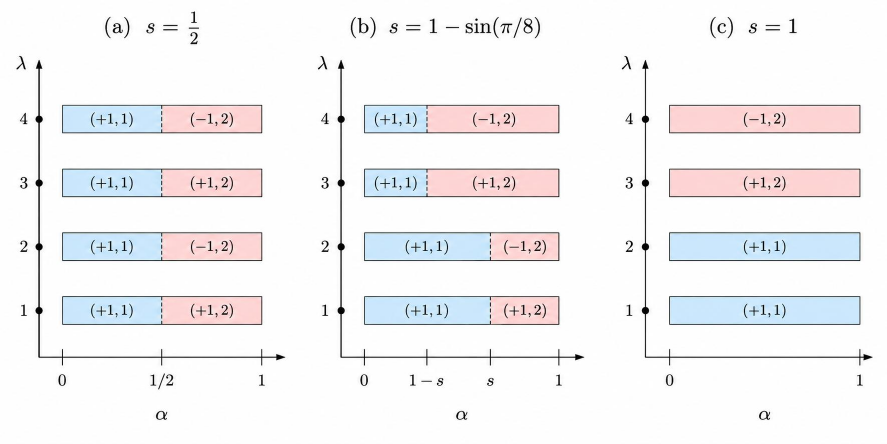}
\caption{Illustration, in the $(\alpha,\lambda)$ plane, of the microscopic
construction for observer~1. The shared variable takes the four discrete
values $\lambda=1,2,3,4$, while the local variable $\alpha$ is continuous
in the interval $[0,1]$. In each row, the two segments correspond to the
two possible questions and are labeled by the associated deterministic
pair $(a_1,q_1)$. The three panels show the cases
(a) $s=\tfrac12$, yielding $S=2$,
(b) $s=1-\sin(\pi/8)$, yielding $S=2\sqrt2$, and
(c) $s=1$, yielding $S=4$. The analogous construction for observer~2 is
obtained by replacing $\alpha$ by $\beta$ and the thresholds
$u_\lambda$ by $v_\lambda=(s,1-s,s,1-s)$; the corresponding
answer assignments are specified separately in the text.}
\label{fig:chsh-alice}
\end{figure}

We now complete the microscopic construction by assigning a definite
answer to each of these question regions; see Fig. \ref{fig:chsh-alice}. In the present example,
for given $(q_i,\lambda)$, the answer is fixed. For example, for $\lambda=2$, observer 1 gives the answer $+1$ for
every value of $\alpha$ leading to question $1$, and the answer $-1$
for every value of $\alpha$ leading to question $2$. The corresponding
microscopic regions are labeled $(+1,1)$ and $(-1,2)$,
respectively. All
four pairs of questions occur with the same probability,
$p(q_1,q_2)=1/4$.

Averaging over the local resources, the conditional mean
answers are
$\overline{a}_{1,q_1}(\lambda)=\pm1$, $
\overline{a}_{2,q_2}(\lambda)=\pm1$. Specifically, the following table holds. 
\begin{equation}
\begin{array}{c|cccc}
\lambda
& \overline{a}_{1,1}(\lambda)
& \overline{a}_{1,2}(\lambda)
& \overline{a}_{2,1}(\lambda)
& \overline{a}_{2,2}(\lambda)
\\ \hline
1 & +1 & +1 & +1 & +1 \\
2 & +1 & -1 & +1 & +1 \\
3 & +1 & +1 & +1 & -1 \\
4 & +1 & -1 & -1 & +1
\end{array}.
\end{equation}

The functions $p_1 (q_1,\lambda)$ and  $p_2 (q_2,\lambda)$ read: 
\begin{equation}
p_1(1,\lambda)
=
(s,s,1-s,1-s) \text{ , }
\qquad
p_1(2,\lambda)
=
(1-s,1-s,s,s) \text{ ,}
\end{equation}
and
\begin{equation}
p_2(1,\lambda)
=
(s,1-s,s,1-s) \text{ , }
\qquad
p_2(2,\lambda)
=
(1-s,s,1-s,s) \text{ .}
\end{equation}

The four correlations take the  simple form
\begin{equation}
E_{11}=E_{12}=E_{21}=r(s)=1-2(1-s)^2,
\qquad
E_{22}=-r(s) \text{ .}
\end{equation}
Consequently,
\begin{equation}
S
=
E_{11}+E_{12}+E_{21}-E_{22}
=
4r(s) \text{ .}
\end{equation}
This single family interpolates continuously between local, quantum,
and post-quantum values. 

For
\begin{equation}
s=\frac{1}{2} \rightarrow r=\frac{1}{2} \rightarrow
S=2 \text{ .}
\end{equation}
Measurement independence holds since $
p_1(q_1,\lambda)
=
p_2(q_2,\lambda)
=
1/2$. The point $S=2$ lies at the border of the local region. 

On the other hand, 
\begin{equation}
s
=
1-\sin\left(\frac{\pi}{8}\right) \rightarrow r=\frac{1}{\sqrt{2}}
\rightarrow   S=2\sqrt{2} \text{ ,}
\end{equation}
corresponds to a violation of measurement independence and to the quantum-mechanical Tsirelson value
$S=2\sqrt{2}$
\cite{Tsirelson:1980}.

Finally, for $s=1$ one obtains
\begin{equation}
s=1 \rightarrow r=1 \rightarrow S=4 \text{ ,}
\end{equation}
beyond $\mathcal{Q}$, 
at the boundary of the projected no-signalling $\mathcal{NS}$ correlator region; see Fig. \ref{fig:chsh}.

In conclusion, the very same deterministic microscopic construction can produce
the Bell-local boundary, the so-called quantum Tsirelson boundary, or the
algebraic CHSH maximum, depending only on the strength of the
correlation between the shared resource and the occurrence of the
questions. 
In particular, abandoning measurement independence does not by itself
provide a mechanism that selects the quantum region from the larger
set accessible under unrestricted measurement dependence.

\subsection{The $(X,Y,Z)$ `twin' correlation space}

\subsubsection{Recall of the main features}

A simple geometrical representation of Bell-local
correlations in the three-setting, binary-outcome scenario is provided
by a tetrahedron in a reduced three-dimensional mixed-correlator space, as shown in Refs.  \cite{Rodrigues:2017sbc,Gazdzicki:2026grg}; see also Ref. \cite{Giacosa:2026yux} for a pedagogical description.

Specifically, we consider three possible questions/settings,
$q=1,2,3$, and binary answers/outcomes $a=\pm1$, together with the 
synchronous, or \textit{exact-twin}, condition given by
\begin{equation}
p(a_1\neq a_2|q,q)=0,
\qquad q=1,2,3
\text{ .}
\label{eq:exacttwin}
\end{equation}
That is, whenever the same question is asked at the two sites, the
two outcomes coincide with probability one
\cite{Alford:2015xpa,Rodrigues:2017sbc,Giacosa:2026yux}\footnote{Within the weaker condition of Ref.~\cite{Gazdzicki:2026grg}, two sites were assumed to be statistically indistinguishable, $p_1(a|q,\lambda)=p_2(a|q,\lambda)$. This may be regarded as a statistical, or stochastic, twin condition: the two sites have the same conditional outcome probabilities, without requiring the outcomes to coincide in each individual realization. This case reduces to the same tetrahedron as the exact twin case discussed in this Section.}.
For dichotomic outcomes this is equivalent to
\begin{equation}
\langle a_1a_2\rangle_{11}
=
\langle a_1a_2\rangle_{22}
=
\langle a_1a_2\rangle_{33}
=
1
\text{ .}
\label{eq:twinDiagonal}
\end{equation}
In addition, we assume exchange symmetry of the conditional outcome
statistics,
\begin{equation}
p(a_1,a_2|q_i,q_j)
=
p(a_2,a_1|q_j,q_i)
\text{ ,}
\label{eq:exchangeXYZ}
\end{equation}
meaning that:
\begin{equation}
\langle a_1a_2\rangle_{ij}
=
\langle a_1a_2\rangle_{ji}
\text{ .}
\end{equation}
Within this exact-twin and exchange-symmetric setting, the independent
off-diagonal mixed moments can be written as
\begin{equation}
X=\langle a_1a_2\rangle_{12} = \langle a_1a_2\rangle_{21}\text{ , }
Y=\langle a_1a_2\rangle_{13}=\langle a_1a_2\rangle_{31}\text{ , }
Z=\langle a_1a_2\rangle_{23}=\langle a_1a_2\rangle_{32}\text{ . }
\end{equation}

In the reduced $(X,Y,Z)$ space, the Bell-local region $\mathcal L$ is the tetrahedron, including its
boundary, with four vertices 
\begin{equation}
C_{1}=(1,1,1)\text{ ,}\qquad
C_{2}=(1,-1,-1)\text{ ,}\qquad
C_{3}=(-1,1,-1)\text{ ,}\qquad
C_{4}=(-1,-1,1)\text{ .}
\end{equation}
In fact, a complete deterministic state assigns three predetermined answers
\begin{equation}
c_{1}=\pm1\text{ ,}\qquad
c_{2}=\pm1\text{ ,}\qquad
c_{3}=\pm1\text{ ,}
\end{equation}
and the corresponding elementary correlation vector is
\begin{equation}
(x,y,z)=(c_{1}c_{2},c_{1}c_{3},c_{2}c_{3})\text{ .}
\end{equation}
It follows immediately that $xyz=1$.
Hence only the four deterministic correlation vectors $C_{1,2,3,4},$
listed above are possible at a given run. 
Under measurement independence, the same ensemble
of deterministic states is sampled for all pairs of questions. Averaging over
many runs therefore produces a common convex combination of the four vertices,
and hence a point inside the tetrahedron or on its boundary. We shall recover
this result below. 

The corresponding quantum region $\mathcal Q$ is larger than the local tetrahedron $\mathcal L$ and is given by the elliptope \cite{Gazdzicki:2026grg,Giacosa:2026yux}:
\begin{equation}
1+2XYZ-X^{2}-Y^{2}-Z^{2}\geq 0 \text{ ,}
\end{equation}so that $\mathcal{L} \subsetneq \mathcal{Q}$.
Its boundary can be reached, for suitable measurement directions, by maximally entangled states, such as the Bell state:
\begin{equation}
|\Phi^{+}\rangle
=
\frac{1}{\sqrt{2}}
\left(
|\uparrow\uparrow\rangle
+
|\downarrow\downarrow\rangle
\right).
\end{equation}
Analogous twin correlations for transverse spin components arise in
Higgs-boson decays into pairs of $\tau$ leptons
\cite{Barr:2024djo,Barr:2021zcp}. 

Finally, in the reduced $(X,Y,Z)$ correlator representation, the
projection of the no-signalling region $\mathcal{NS}$ corresponds to the
cube $[-1,1]^3$; see Fig.~\ref{fig:m1m1m1}. Slices are presented in
Fig.~\ref{fig:xyz_slices}. As stressed in Appendix~A, the coordinates
$(X,Y,Z)$ alone do not determine whether a particular microscopic
realization satisfies statistical no-signalling.

In passing by, we recall that the corresponding exact \textit{anti-twin}, or anti-synchronous, condition is given by \cite{Giacosa:2026yux}: 
\begin{equation}
p(a_1=a_2|q,q)=0,
\qquad q=1,2,3
\text{ ,}
\label{eq:antitwin}
\end{equation}
or, equivalently,
\begin{equation}
\langle a_1a_2\rangle_{qq}=-1,
\qquad q=1,2,3
\text{ .}
\end{equation}
The situation amounts to the replacement
$(X,Y,Z)\rightarrow(-X,-Y,-Z)$, 
thus the anti-twin tetrahedron is defined by the vertices $(-1,-1,-1),$ $(-1,1,1),$
$(1,-1,1),$ $(1,1,-1)$ with inequalities%
\begin{equation}
X+Y+Z\leq1\text{ , }
X-Y-Z\leq1\text{ , }
-X+Y-Z\leq1\text{ , }
-X-Y+Z\leq1\text{ .}
\end{equation}
The reflected quantum elliptope is defined by $1-2XYZ-(X^{2}+Y^{2}+Z^{2})\geq0$.
 The rotationally
invariant spin singlet
\begin{equation}
|\Psi^{-}\rangle
=
\frac{1}{\sqrt{2}}
\left(
|\uparrow\downarrow\rangle
-
|\downarrow\uparrow\rangle
\right)
\end{equation}
provides the canonical anti-twin quantum state reaching the quantum boundary. A physical realization occurs in positronium decays
\cite{Moskal:2024fpv,Kumar:2023xpx}. In a QFT framework, both twin and anti-twin appear in the two-photon decay of scalar and pseudoscalar mesons with notable differences in their decay amplitudes \cite{Giacosa:2007bs}.

The anti-twin formulation is closely
related to the Bell--Wigner argument
\cite{Wigner:1970}; see also
Refs.~\cite{Home:2014vys,Hess:2017mwi} for more recent discussions and
Refs.~\cite{Sakurai:2011zz,Silagadze:2009mi,Masina:2024qag} for
didactic treatments. More generally, geometrical methods have proved
useful in the analysis and construction of Bell inequalities with
several measurement settings; see, e.g.,
Ref.~\cite{Ryu:2025kde}.

\begin{figure}[!htbp]
\centering
\includegraphics[width=0.85\textwidth]{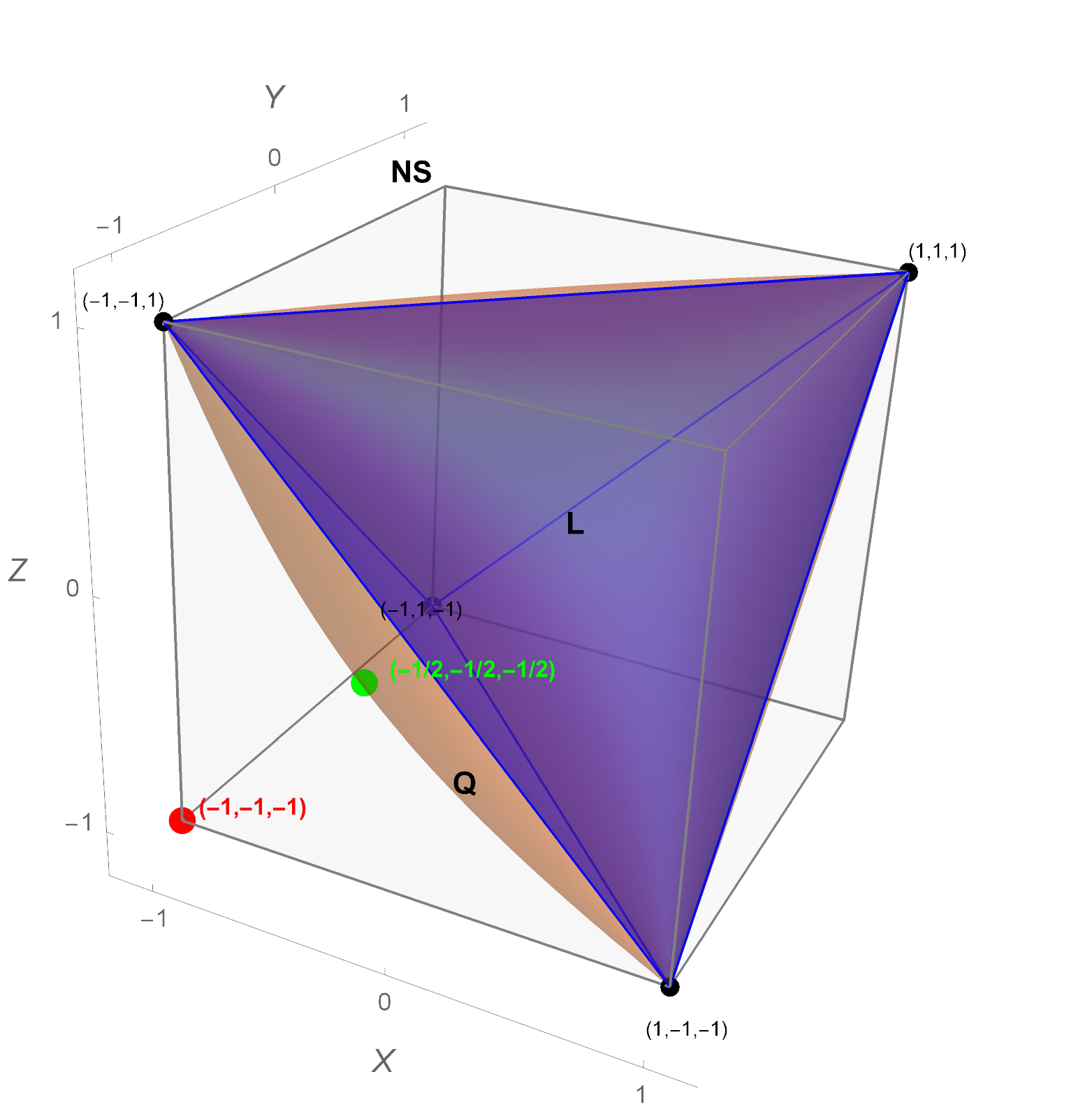}
\caption{Geometrical representation of the symmetric three-setting
correlation space in the $(X,Y,Z)$ correlation space. The local region $\mathcal{L}$ is the tetrahedron
generated by the four deterministic vertices
$(1,1,1)$, $(1,-1,-1)$, $(-1,1,-1)$, and $(-1,-1,1)$.
The quantum region $\mathcal{Q}$ is the elliptope defined by
$1+2XYZ-X^{2}-Y^{2}-Z^{2}\geq 0$, while the no-signalling region
corresponds to the cube $[-1,1]^3$. The green dot 
$(-1/2,-1/2,-1/2)$ is outside the local domain but at the border of the quantum one. The red point
$(-1,-1,-1)$ lies outside both the local tetrahedron and the quantum
elliptope. Both can be realized by the measurement-dependent
deterministic construction discussed in the text.}
\label{fig:m1m1m1}
\end{figure}

\begin{figure}[ht]
\centering
\includegraphics[width=\textwidth]{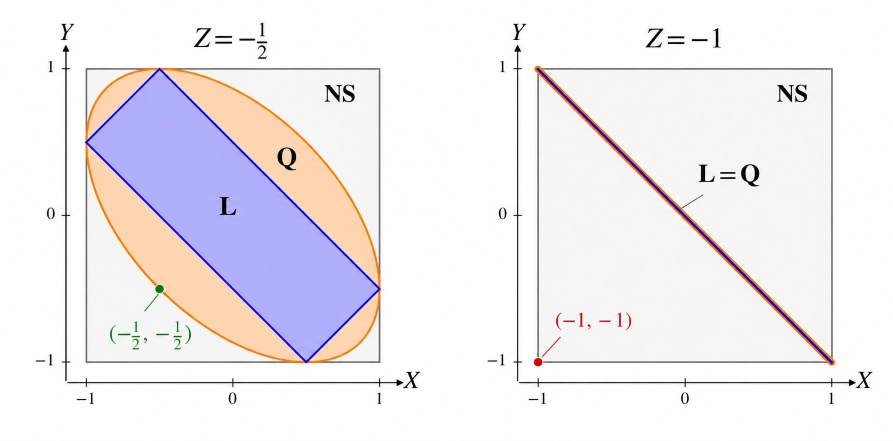}
\caption{Sections of the local tetrahedron, quantum elliptope, and
no-signalling cube in the twin $(X,Y,Z)$ correlation space.
Left: at $Z=-1/2$, the local section is the blue rectangle
$|X+Y|\leq 1/2$, $|X-Y|\leq 3/2$, while the quantum section is
the orange ellipse $X^2+XY+Y^2\leq 3/4$.
The green point represents $(X,Y,Z)=(-1/2,-1/2,-1/2)$ and lies on
the quantum boundary but outside the local region.
Right: at $Z=-1$, the local and quantum sections coincide with the
segment $Y=-X$, $-1\leq X\leq 1$.
The red point represents $(X,Y,Z)=(-1,-1,-1)$ and lies outside
both sections.
In each panel, the gray square is the section of the no-signalling
cube.}
\label{fig:xyz_slices}
\end{figure}

We now turn to the study of the exact twin system within the formalism introduced in this work. 
The connection with the preceding CHSH discussion is immediate. Since
throughout this subsection we consider the symmetric twin case, the
conditional mean associated with a given question is, after averaging over the local resources, the same at the two
sites. 
For the explicit twin models considered below, we impose from the outset
a simple microscopic site symmetry. Namely, the two observers are
described by the same deterministic response rule and by the same
fundamental ontic response function:
\begin{equation}
R_1(a,q,\xi,\lambda)
=
R_2(a,q,\xi,\lambda)
\equiv
R(a,q,\xi,\lambda),
\qquad
A(\xi)=B(\xi)
\text{ .}
\end{equation}
Here $\xi$ denotes the local-resource variable, corresponding to
$\alpha$ at observer 1 and to $\beta$ at observer 2. It follows
immediately that
\begin{equation}
p_1(a,q,\lambda)=p_2(a,q,\lambda) \equiv p(a,q,\lambda) \text{ and }
p_1(q,\lambda)=p_2(q,\lambda)
\equiv p(q,\lambda) \text{ ,}
\end{equation}
and therefore
\begin{equation}
p_1(a|q,\lambda)=p_2(a|q,\lambda) \text{ , }
\overline a_{1,q}(\lambda)
=
\overline a_{2,q}(\lambda)
\equiv
\overline a_q(\lambda)
\text{ .}
\end{equation}


Turning to $(X,Y,Z)$, Eq.~(\ref{eq:Eij-general})
gives
\begin{equation}
X
=
\int d\lambda\,
\rho(\lambda|1,2)\,
\bar{a}_1(\lambda)\bar{a}_2(\lambda) \text{ , } Y
=
\int d\lambda\,
\rho(\lambda|1,3)\,
\bar{a}_1(\lambda)\bar{a}_3(\lambda) \text{ , } Z
=
\int d\lambda\,
\rho(\lambda|2,3)\,
\bar{a}_2(\lambda)\bar{a}_3(\lambda) \text{ .}
\end{equation}

When measurement independence holds, the three conditional distributions
reduce to the same distribution $\Lambda(\lambda)$: 
\begin{equation}
X
=
\int d\lambda\,\Lambda(\lambda)\overline{a}_1(\lambda)\overline{a}_2(\lambda) \text{ , }Y
=
\int d\lambda\,\Lambda(\lambda)\overline{a}_1(\lambda)\overline{a}_3(\lambda) \text{  , } Z
=
\int d\lambda\,\Lambda(\lambda)\overline{a}_2(\lambda)\overline{a}_3(\lambda) \text{ ,}
\end{equation}
from which the tetrahedral Bell inequalities depicted in Fig. \ref{fig:m1m1m1} follow as:
\begin{align}
X+Y+Z \geq -1 \text{ , } X-Y-Z \geq -1 \text{ , } -X+Y-Z \geq -1 \text{ , }
-X-Y+Z \geq -1\text{ . }
\end{align}
For a short proof, we rewrite them as
\begin{equation}
\sigma_1 X+\sigma_2 Y+\sigma_3Z =\int d\lambda \Lambda(\lambda)f_{\boldsymbol{\sigma}}(\bar{a}_1,\bar{a}_2,\bar{a}_3)\geq-1,
\end{equation}
where 
\begin{equation}
\sigma_1,\sigma_2,\sigma_3\in\{-1,+1\}
\text{ , }
\sigma_1\sigma_2\sigma_3 = 1 \text{ , } f_{\boldsymbol{\sigma}}(\bar{a}_1,\bar{a}_2,\bar{a}_3)
=
\sigma_1\bar{a}_1\bar{a}_2+
\sigma_2\bar{a}_1\bar{a}_3+
\sigma_3\bar{a}_2\bar{a}_3 \text{ .}
\end{equation}
Since $f_{\boldsymbol{\sigma}}(\bar{a}_1,\bar{a}_2,\bar{a}_3)$ is linear in each variable, its minimum on the cube
$[-1,1]^3$ is attained at a vertex, where
$\bar{a}_i=\pm1$. Owing to the condition $\sigma_1\sigma_2\sigma_3=1$, at every vertex
$f_{\boldsymbol{\sigma}}$ takes only the values $3$ or $-1$. Thus,
$f_{\boldsymbol{\sigma}}\geq-1$, proving all four inequalities.

When measurement independence is abandoned, 
\begin{equation}
\rho(\lambda|1,2) \text{ , }
\rho(\lambda|1,3) \text{ , }
\rho(\lambda|2,3) \text{ , }
\end{equation}
may differ. The three coordinates are then obtained from different
sub-ensembles of the underlying deterministic model, and the common-weight
argument leading to the tetrahedron no longer applies. Correlations outside
the local tetrahedron, and even outside the quantum elliptope,  become possible, as we show in the following.

\subsubsection{Discrete (super)deterministic models
}
\begin{figure}[ht]
\centering
\includegraphics[width=0.95\textwidth]{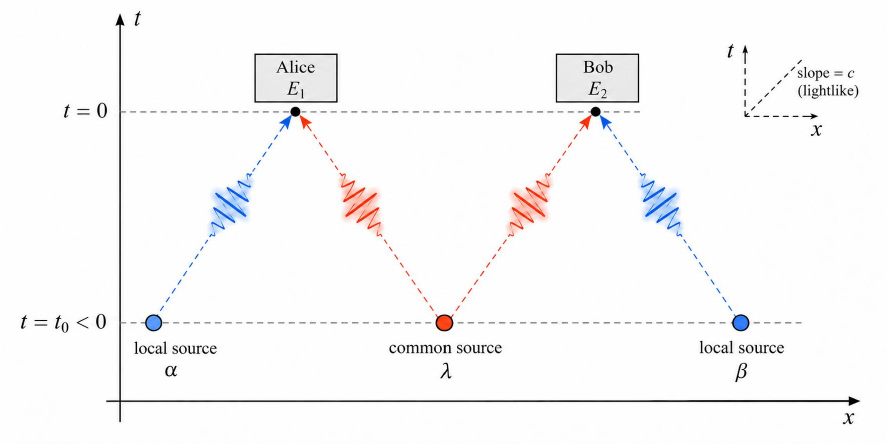}
\caption{Schematic spacetime representation of local and shared
resources. The measurement events $E_1$ and $E_2$ of Alice and Bob
take place at $t=0$. At the earlier time $t=t_0<0$, the local
resources $\alpha$ and $\beta$ are represented, for illustration, by
classical electromagnetic wave packets propagating toward Alice and
Bob, respectively. The shared resource $\lambda$ is represented by a
common source that emits classical electromagnetic wave packets toward
both measurement events. Different values of $\alpha$, $\beta$, and
$\lambda$ may correspond to different states or configurations of the
respective signals. Electromagnetic waves are used here only
as a convenient illustration of signals propagating at the speed $c$;
no quantum properties of light are assumed or used in the construction.}
\label{fig:shared_source}
\end{figure}

\begin{figure}[ht]
\centering
\includegraphics[width=\textwidth]{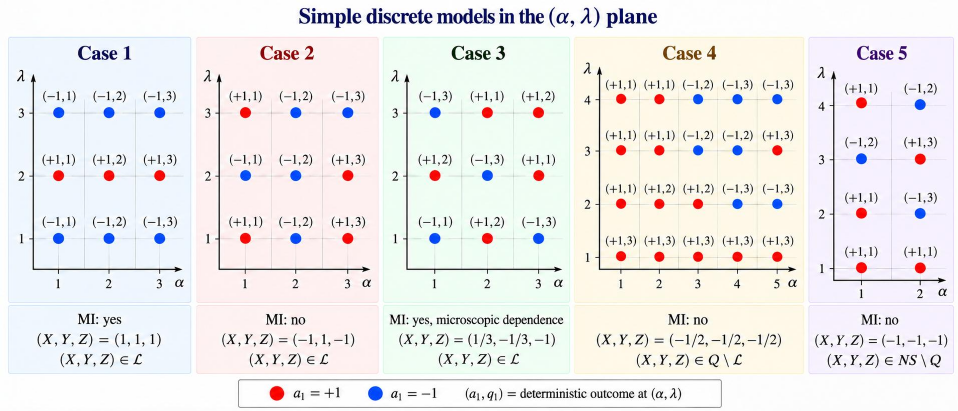}
\caption{Discrete deterministic models in the $(\alpha,\lambda)$ plane.
Each point represents a microscopic state $(\alpha,\lambda)$, with the
corresponding realized pair $(a_1,q_1)$ indicated above it. See text for details. 
}
\label{fig:discrete_models}
\end{figure}

We discuss specific deterministic models in which $\alpha$, $\beta$ and $\lambda$ take discrete values. Physically, Fig. \ref{fig:shared_source} depicts the realization of $\alpha$, $\beta$ and $\lambda$ via electromagnetic waves while Fig.~\ref{fig:discrete_models} summarizes the realized $(a_1,q_1)$ outcomes for a given
$(\alpha,\lambda)$-pair at Alice's station. Observer~2, Bob,
is described by the same table with $\alpha$ replaced by $\beta$. 

\bigskip

\textbf{Case 1: a simple measurement-independent model.}

Consider
$\alpha, \beta, \lambda=1,2,3$, and $A(\alpha = 1,2,3)=1/3$, $B(\beta= 1,2,3)=1/3$, $\Lambda(\lambda=1,2,3)=1/3$, 
as well as the deterministic table with $(a_1,q_1)$ entires below. 
\begin{equation}%
\begin{array}
[c]{c|ccc}
& \alpha=1 & \alpha=2 & \alpha=3\\\hline
\lambda=1 & (-1,1) & (-1,2) & (-1,3)\\
\lambda=2 & (+1,1) & (+1,2) & (+1,3)\\
\lambda=3 & (-1,1) & (-1,2) & (-1,3)
\end{array}
\end{equation}
The corresponding deterministic question-selection functions are therefore
\begin{equation}
q_1^{\mathrm{det}}(\alpha,\lambda)= q_1^{\mathrm{det}}(\alpha)= \alpha \text{ , }
q_2^{\mathrm{det}}(\beta,\lambda)=q_2^{\mathrm{det}}(\beta)= \beta \text{ with }
\alpha,\beta=1,2,3 \text{ .}
\end{equation}
Thus, this model realizes microscopic independence in the sense defined in Eq. (\ref{eq:microind}) of Sec.~3.
For every value of $\lambda$ one obtains
\begin{equation}
p_1(q,\lambda)=p_2(q,\lambda)=p(q,\lambda)  =
\sum_{\alpha:\,q^{\mathrm{det}}(\alpha,\lambda)=q} A(\alpha) = \frac{1}{3}\text{ ; } p(q)
=
\sum_{\lambda}\Lambda(\lambda)p(q,\lambda)
=
\frac{1}{3}, \qquad q=1,2,3 \text{ .}
\end{equation}
The questions are statistically independent of the shared variable $\lambda$ in agreement with 
Eq. (\ref{statqind}) (statistical question-selection independence).
The point realized in this example is:
\begin{equation}
    (X,Y,Z) = (1,1,1) \text{ ,}
\end{equation}
being one of the local vertices of Fig. \ref{fig:m1m1m1}. 

\bigskip

\textbf{Case 2: a simple measurement-dependent model}

Consider now
$\alpha,\beta=1,2,3,$ and $\lambda=1,2$
with uniform probabilities,
$A(\alpha=1,2,3)=1/3$, $B(\beta=1,2,3)=1/3$, $\Lambda(\lambda=1,2)=1/2$, and the deterministic $(a_1,q_1)$-table below.
\begin{equation}%
\begin{array}
[c]{c|ccc}
& \alpha=1 & \alpha=2 & \alpha=3\\\hline
\lambda=1 & (+1,1) & (-1,2) & (+1,3)\\
\lambda=2 & (+1,1) & (-1,2) & (-1,2)
\end{array}
\end{equation}
The deterministic question-selection function for observer 1 is
\begin{equation}
q_1^{\mathrm{det}}(1,\lambda=1,2)=1 \text { , }
q_1^{\mathrm{det}}(2,\lambda=1,2)=2 \text{ , }q_1^{\mathrm{det}}(3,1)=3 \text{ , }
q_1^{\mathrm{det}}(3,2)=2 \text{ .}
\end{equation}
Observer~2 is described analogously,
with $\alpha$ replaced by $\beta$.
Thus, unlike case~1, the question-selection rule depends explicitly on
the shared variable $\lambda$ and
microscopic independence of Eq. (\ref{eq:microind}) is violated.

The question-selection probabilities now depend on the shared resource
(recall that $p_1(q,\lambda)=p_2(q,\lambda)=p(q,\lambda)$):
\begin{equation}
p(1,1)=p(1,2)=\frac{1}{3} \text{ , }
p(2,1)=\frac{1}{3} \text{ , }
p(2,2)=\frac{2}{3} \text{ , } p(3,1)=\frac{1}{3} \text{ , }
p(3,2)=0 \text{ .}
\end{equation}
Thus, while $p(1,\lambda)$ is independent of $\lambda$, the functions
$p(2,\lambda)$ and $p(3,\lambda)$ are not. 
Also, statistical question independence of Eq. (\ref{statqind}) is broken.
The corresponding conditional distributions of the shared resource are
\begin{equation}
\rho(\lambda|1,2)
=
\left(
\frac{1}{3},
\frac{2}{3}
\right) \text{ whereas } \rho(\lambda|1,3)
=
\rho(\lambda|2,3)
=
(1,0) \text{ .}
\end{equation}
Whenever the pair $(1,2)$ occurs, the answer associated with question $1$ is
$+1$, whereas the answer associated with question $2$ is $-1$. Consequently,
$X=-1$. The pair $(1,3)$ can occur only for $\lambda=1$. The corresponding answers are
both $+1$, and therefore $Y=+1$.
Finally, the pair $(2,3)$ can also occur only for $\lambda=1$. The
corresponding answers are $-1$ and $+1$, respectively, and hence
$Z=-1$. This measurement-dependent model gives
\begin{equation}
(X,Y,Z)=(-1,+1,-1).
\end{equation}
The resulting point happens to be also a vertex of the classical tetrahedron. The
importance of the example is therefore not that it lies outside the classical
region, but that it exhibits explicitly how the different questions can select
different sub-ensembles of the shared variable, but the final outcome may still belong to the local region.

\bigskip

\textbf{Case 3: microscopic dependence without statistical measurement
dependence.}

Take
$\alpha, \beta , \lambda=1,2,3$,
together with uniform probabilities,   
$A(\alpha = 1,2,3)=1/3$, $B(\beta= 1,2,3)=1/3$, $\Lambda(\lambda=1,2,3)=1/3$, and the following $(a_1,q_1)$-table.
\begin{equation}%
\begin{array}
[c]{c|ccc}
& \alpha=1 & \alpha=2 & \alpha=3\\\hline
\lambda=1 & (-1,1) & (+1,2) & (-1,3)\\
\lambda=2 & (+1,2) & (-1,3) & (+1,1)\\
\lambda=3 & (-1,3) & (+1,1) & (+1,2)
\end{array}
\end{equation}
In this case, the microscopic question-selection rule explicitly depends on the
shared variable $\lambda$. For example, at fixed $\alpha=1$, the function $q_1^{\mathrm{det}}(\alpha,\lambda)$ reads:
\begin{equation}
q_1^{\mathrm{det}}(1,1)=1\text{ , }q_1^{\mathrm{det}}(1,2)=2\text{ , } q_1^{\mathrm{det}}(1,3)=3\text{ .}
\end{equation}
One cannot write the microscopic rule simply as $q_1^{\mathrm{det}}(\alpha)$. The same expression holds for the second observer upon exchanging $\alpha$ with $\beta$.
However, within this setup, 
\begin{equation}
    p_1(q,\lambda)=p_2(q,\lambda)\equiv p(q,\lambda)=p(q)=1/3 \text{ .}
\end{equation}
The questions and the shared variable are therefore statistically independent (in the sense of Eq. (\ref{statqind}))
despite the explicit microscopic dependence of
$q^{\mathrm{det}}(\alpha,\lambda)$. 
This example shows that microscopic independence is a sufficient microscopic condition for measurement independence, but it is not a
necessary one. Namely, microscopic functional dependence on $\lambda$ may disappear
after averaging over the local resources $\alpha,\beta$. The resulting point
\begin{equation}
(X,Y,Z)=\left(\frac{1}{3},-\frac{1}{3},-1\right)
\end{equation}
belongs to the local region, as expected.

\bigskip

\textbf{Case 4: a quantum nonlocal point}.

We now construct a measurement-dependent deterministic model that
reproduces a point beyond the local region. 
Consider
$\alpha , \beta =1,2,3,4,5,
$ and $\lambda=1,2,3,4, $ with $A(\alpha)=B(\beta)=1/5$ , $\Lambda(\lambda)=1/4$, 
and the deterministic $(a_1,q_1)$-table below.
\begin{equation}
\begin{array}{c|ccccc}
& \alpha=1 & \alpha=2 & \alpha=3 & \alpha=4 & \alpha=5 \\ \hline
\lambda=1
& (+1,3) & (+1,3) & (+1,3) & (+1,3) & (+1,3) \\
\lambda=2
& (+1,1) & (+1,2) & (+1,2) & (-1,3) & (-1,3) \\
\lambda=3
& (+1,1) & (+1,1) & (-1,2) & (-1,2) & (+1,3) \\
\lambda=4
& (+1,1) & (+1,1) & (-1,2) & (-1,3) & (-1,3)
\end{array}
\end{equation}
One obtains $q_1^{\mathrm{det}}(\alpha,\lambda)$ as:
\begin{equation}
q_1^{\mathrm{det}}(\alpha,\lambda)
=
\begin{cases}
(3,3,3,3,3), & \lambda=1,\\
(1,2,2,3,3), & \lambda=2,\\
(1,1,2,2,3), & \lambda=3,\\
(1,1,2,3,3), & \lambda=4,
\end{cases}
\end{equation}
where the entries correspond to
$\alpha=1,\ldots,5$. Observer~2 is described by the same
question-selection rule with $\alpha$ replaced by $\beta$.
Thus, the microscopic question-selection rule depends explicitly on the
shared variable $\lambda$, and microscopic independence is violated. The resulting function $p_{1,2}(q,\lambda)=p(q,\lambda)$ is expressed below. 
\begin{equation}
\begin{array}{c|ccc}
\lambda
& p(1,\lambda)
& p(2,\lambda)
& p(3,\lambda) \\ \hline
1 & 0   & 0   & 1   \\
2 & 1/5 & 2/5 & 2/5 \\
3 & 2/5 & 2/5 & 1/5 \\
4 & 2/5 & 1/5 & 2/5
\end{array}
\end{equation}
The occurrence of the questions therefore depends on $\lambda$, and
measurement independence is not fulfilled. Namely, for the three mixed pairs, 
\begin{equation}
\rho(\lambda|1,2)
=
\left(0,\frac14,\frac12,\frac14\right) \text{ , } \rho(\lambda|1,3)
=
\left(0,\frac14,\frac14,\frac12\right) \text{ , } \rho(\lambda|2,3)
=
\left(0,\frac12,\frac14,\frac14\right) \text{ ,}
\end{equation}
where the entries are ordered as $\lambda=1,2,3,4$. This deterministic measurement-dependent model gives
\begin{equation}
(X,Y,Z)
=
\left(
-\frac{1}{2},
-\frac{1}{2},
-\frac{1}{2}
\right)
 \text{ .}
\end{equation}
This point lies outside the local tetrahedron, since
$X+Y+Z=-\frac{3}{2}<-1$,
but it belongs to the quantum boundary,
\begin{equation}
1+2XYZ-X^2-Y^2-Z^2=0 \text{ ;}
\end{equation}
see Figs. \ref{fig:m1m1m1} and \ref{fig:xyz_slices}.
Hence, this deterministic example shows explicitly how
measurement-dependent question selection can generate a correlation
belonging to $\mathcal{Q}\setminus\mathcal{L}$. This is an explicit case in which measurement dependence reproduces
a quantum correlator point outside the local region.

\bigskip

\textbf{Case 5: the point $X=Y=Z=-1$}.

A particularly striking measurement-dependent example can be constructed
using three values of the variables: 
$\alpha, \beta , \lambda=1,2,3$ together with  uniform distributions $A(\alpha=1,2,3)=B(\beta=1,2,3)=\Lambda(\lambda=1,2,3)=1/3$.
Consider also the following $(a_1,q_1)$-table. 
\begin{equation}%
\begin{array}
[c]{c|ccc}
& \alpha=1 & \alpha=2 & \alpha=3\\\hline
\lambda=1 & (+1,1) & (+1,1) & (-1,2)\\
\lambda=2 & (+1,1) & (+1,1) & (-1,3)\\
\lambda=3 & (+1,2) & (+1,2) & (-1,3)
\end{array}
\end{equation}
The question-selection probabilities depend strongly on $\lambda$. 
The deterministic question-selection function for observer~1 is
\begin{align}
&q_1^{\mathrm{det}}(1,1)=q_1^{\mathrm{det}}(2,1)=1,
\qquad
q_1^{\mathrm{det}}(3,1)=2,
\nonumber\\
&q_1^{\mathrm{det}}(1,2)=q_1^{\mathrm{det}}(2,2)=1,
\qquad
q_1^{\mathrm{det}}(3,2)=3,
\nonumber\\
&q_1^{\mathrm{det}}(1,3)=q_1^{\mathrm{det}}(2,3)=2,
\qquad
q_1^{\mathrm{det}}(3,3)=3.
\end{align}
Thus, the microscopic question-selection
rule depends explicitly on the shared variable $\lambda$. Observer~2 is, as usual, described by the same question-selection rule with
$\alpha$ replaced by $\beta$.

The corresponding
question-selection probabilities are (using $p_2(q,\lambda)=p_1(q,\lambda)=p(q,\lambda)$) reads: 
\begin{equation}
\begin{array}{c|ccc}
& p(1,\lambda) & p(2,\lambda) & p(3,\lambda)\\
\hline
\lambda=1 & 2/3 & 1/3 & 0\\[2mm]
\lambda=2 & 2/3 & 0 & 1/3\\[2mm]
\lambda=3 & 0 & 2/3 & 1/3
\end{array}
\end{equation}
Measurement independence is violated. The products
entering the three mixed question pairs have support on a single value
of $\lambda$:
\begin{equation}
(q_1=1,q_2=2)\longleftrightarrow\lambda=1 \text{ , }(1,3)\longleftrightarrow
\lambda=2 \text{ , }(2,3)\longleftrightarrow\lambda=3 \text{ , }
\end{equation}
or equivalently:
\begin{equation}
\rho(\lambda|1,2)=\delta_{\lambda,1} \text{ , }
\rho(\lambda|1,3)=\delta_{\lambda,2} \text{ , }
\rho(\lambda|2,3)=\delta_{\lambda,3} \text{ . }
\end{equation}
The pair of questions $(1,2)$ can occur only for $\lambda=1$. For this value of $\lambda$, question $1$ always has answer $+1$, whereas question
$2$ always has answer $-1$. Therefore,
$X=-1$.
Similarly, the pair $(1,3)$ can occur only for $\lambda=2$. Again the two
corresponding answers are $+1$ and $-1$, respectively, and hence
$Y=-1$.
Finally, the pair $(2,3)$ can occur only for $\lambda=3$. Question $2$ then
has answer $+1$, while question $3$ has answer $-1$. Consequently,
$Z=-1$.
The model therefore realizes
\begin{equation}
(X,Y,Z)=(-1,-1,-1) \text{ ;}
\end{equation}
see Figs. \ref{fig:m1m1m1} and \ref{fig:xyz_slices}.
No single deterministic assignment of three dichotomic answers can satisfy all
three anticorrelation conditions simultaneously. Indeed, in a
measurement-independent deterministic model the elementary pair correlations
obey
$xyz=1$.
The present construction evades this restriction because the three
correlations are evaluated on three different question sub-ensembles.

The point $(-1,-1,-1)$ provides a
particularly simple discrete illustration of how abandoning measurement
independence enlarges the accessible $(X,Y,Z)$ correlation space beyond the quantum region $\mathcal{Q}$. For a detailed discussion of post-quantum events within this setup, see Ref. \cite{Gazdzicki:2026dev}

\subsection{Discussion: what do these examples teach us? }

The examples above allow us to summarize the following general
features of the deterministic construction.

\begin{itemize}

\item While factorization of hidden-label ensemble probabilities of Eq. (\ref{fact}) and microscopic independence of (\ref{eq:microind}) lead to measurement independence in Eq. (\ref{eq:MIIntro}) and thus to the local region $\mathcal{L}$ (case 1), its explicit violation does not necessarily lead to a realization outside it (case 2).

\item An explicit microscopic dependence of the question
selection on the shared label $\lambda$, 
does not necessarily imply a statistical violation
of measurement independence (case 3): $q_1^{det}(\alpha, \lambda)$ depends on $\lambda$ but $p_1(q_1,\lambda)=p_1(q_1)$ doesn't. This case may look somewhat artificial since the microscopic violation is constructed to be washed out when the local variables are integrated out: statistical question-selection does not depend on the shared label, see Eq. (\ref{statqind}). It serves, however, as a conceptual argument: the Bell starting point of Eq. (\ref{eq:BellFormIntro}) may also be realized even if microscopic independence of Eq. (\ref{eq:microind}) is violated. 

\item Once measurement independence is abandoned, different pairs of
questions may select different subensembles of the same underlying
distribution $\Lambda(\lambda)$. This is the mechanism responsible for
the enlargement of the accessible correlation region. In the CHSH
example, one may reach the Bell-nonlocal quantum value
$S=2\sqrt{2}$ and the post-quantum algebraic value $S=4$. Likewise,
in the three-setting twin example, measurement-dependent models can
generate points in $\mathcal Q\setminus\mathcal L$ as well as
post-quantum points outside $\mathcal Q$ (cases 4 and 5).

\item Measurement dependence does not by itself select quantum mechanics.
Recovering quantum theory requires
\begin{equation}
p(a_1,a_2|q_1,q_2)
=
p_{\rm QM}(a_1,a_2|q_1,q_2)
\end{equation}
for all questions and answers. The examples above confirm the known result that suitable
question-selection functions can reproduce particular quantum
correlations (case 4), but the same freedom also permits post-quantum ones (case 5).

\item The violation of measurement independence also removes the automatic
guarantee of statistical no-signalling. Indeed, when
$\rho(\lambda|q_1,q_2)$ depends on the measurement settings, the
one-observer marginals may acquire a dependence on the remote setting.
Thus, statistical signalling may arise, although it is not unavoidable; see Appendix~A for details.

\item
The issue of superdeterminism may also depend on whether collapse of the wave function is
regarded as a genuine physical process; see the review in
Ref.~\cite{Bassi:2003gd} and the discussion in
Ref.~\cite{Giacosa:2014kay}. If collapse is fundamentally stochastic,
the assumption of a fully deterministic description adopted here no
longer applies. The relation between physical collapse mechanisms and
measurement independence therefore constitutes a separate question
that lies beyond the scope of the present analysis.

\end{itemize}

\section{Conclusions}

In this work, we have presented a general formulation of (super)determinism in the context of Bell
experiments in which questions and answers are treated on the same footing. In fact, within
a fully deterministic description, not only the outcome of a measurement (the obtained answer), but
also which measurement is performed (the posed question) must be equally fixed by appropriate hidden variables. The fundamental objects of our approach are 0-1 response functions as well as a probability distribution of the hidden variables. 

More specifically. we have shown how the usual Bell
factorization emerges and, at the same time, how the assumption of measurement
independence can be recovered explicitly under rather general and intuitive requirements. 
Namely, when the ensemble distribution of the local variables
$\alpha,\beta$ and the shared variable $\lambda$ factorizes, and the questions/measurement settings are determined by
physical processes
independent of the hidden variable $\lambda$ shared by both systems (microscopic independence), measurement independence takes place in a fully deterministic setup. These two conditions are summarized by the conditions
\begin{equation}
\boxed{g(\alpha,\beta,\lambda)
=A(\alpha)B(\beta)\Lambda(\lambda) \text { ; } q_1^{\mathrm{det}}(\alpha,\lambda) = q_1^{\mathrm{det}}(\alpha) \text {  ,  } q_2^{\mathrm{det}}(\beta,\lambda) = q_2^{\mathrm{det}}(\beta) \text{ , } }
\label{last}
\end{equation}
where $g(\alpha,\beta,\lambda)$ is the probability density function for the three hidden labels addressing the repetition of the experiment (but, in each run, of course only a given triple $(\alpha,\beta,\lambda)$ is realized), and $q_1^{\mathrm{det}}(\alpha,\lambda) =1,2,3$ and $q_2^{\mathrm{det}}(\beta,\lambda) =1,2,3$ are the questions asked at the first and second locations for given $(\alpha,\lambda)$ and $(\beta,\lambda)$ pairs. The two conditions of Eq. (\ref{last}) are the ensemble factorization and the \textit{microscopic independence} of the questions on the shared variable $\lambda$, respectively.  
\begin{equation}
    \boxed{\text{Eq. (\ref{last})} \Rightarrow \text{Eq. (\ref{eq:MIIntro})}: \rho(\lambda|q_1,q_2)=\Lambda(\lambda) \text { . } }
\end{equation}

While retaining the factorization of the ensemble distribution,
the requirement of microscopic independence in Eq.~(\ref{last})
can be replaced by the weaker condition of \textit{statistical
question-selection independence}:
\begin{equation}
\boxed{
p_1(q_1,\lambda)=p_1(q_1)
\text{ , }
p_2(q_2,\lambda)=p_2(q_2) \Rightarrow \rho(\lambda|q_1,q_2)=\Lambda(\lambda) \text {. }
}
\label{lastlast}
\end{equation}
Remarkably, this condition may be fulfilled even when the microscopic
question-selection functions depend explicitly on $\lambda$. Thus, the conditions in Eq.~(\ref{last}) imply those in
Eq.~(\ref{lastlast}), but the converse need not hold.

In this respect, the present formulation 
makes clear why measurement independence may be a very reasonable assumption
in actual Bell experiments. Bell-inequality violations therefore exclude all Bell-local models with
measurement independence, including the deterministic models satisfying
the sufficient conditions in Eq.~(\ref{last}), as well as the weaker but also sufficient statistical question independence in Eq.~(\ref{lastlast}).
Experiments in which the settings are determined using photons of cosmic
origin \cite{Handsteiner:2016ulx,Rauch:2018rvx} or by randomized human
choice of the settings \cite{BIGBellTest:2018ebd} provide particularly
striking examples of this strategy. In particular, for the first pair
of quasars considered in Ref.~\cite{Rauch:2018rvx}, one would need to
go back to the first 650 million years after the Big Bang to find a
possible common causal origin of the two photon emission events.
Future experiments employing signals from even earlier cosmological
epochs could push this limit further back.

There is, however, an interesting difference between the Minkowski
space-time depicted in Fig.~1 and our actual Universe. In the former,
as we move further back in time, the common region associated with
$\lambda$ becomes increasingly large relative to the exclusive regions
associated with $\alpha$ and $\beta$. Yet, the existence of a common
causal past does not necessarily imply the existence of statistical
correlations: the ensemble distribution $g(\alpha,\beta,\lambda)$
may still factorize, at least to a very good approximation.
As argued in Ref.~\cite{Ciepielewski:2020lav}, given the enormous
number of degrees of freedom not explicitly considered, there is
no compelling reason to expect appreciable statistical correlations
between the few variables relevant to a Bell experiment, even if
the Universe is fully deterministic.

In our actual Universe, moreover, the available post-inflationary
conformal time is limited. Imagine, for instance, that the questions
at the two locations are determined using photons from opposite
regions of the cosmic microwave background, as envisaged in
Ref.~\cite{Gallicchio:2013}. The past light cones of the two photon
emission events do not intersect during the post-inflationary
history of the Universe. In order to find a common causal origin
of these two events, one would therefore need to go back to the
inflationary epoch or possibly even before it. Although this does
not by itself guarantee measurement independence, it makes the
connection between superdeterminism and cosmology particularly
intriguing. Quite remarkably, in order to understand the correlations
between two photons measured today in a laboratory within a
superdeterministic approach, we might eventually need to understand
the very early history of our Universe. Such a possibility cannot be excluded a priori, but it would be
truly remarkable and would call for a physical explanation.

The notion of \textquotedblleft free
will\textquotedblright\ is sometimes invoked in discussions of Bell's theorem
and measurement independence: the experimenter is free to choose questions/settings \cite{BellShimonyHorneClauser:1985,tHooft:2007oio}. From the perspective of this work, however, no such
notion is required. 
Measurement
independence is an independent assumption between physical
variables, and neither its validity nor its violation requires attributing any
special status to a human choice.
Indeed, Brans \cite{Brans:1988} already emphasized that deterministic settings may nevertheless be statistically uncorrelated. In this work, this possibility is made explicit and natural by introducing microscopic independence and by giving concrete conditions and examples for its realization.

Since Bell inequalities are violated, one possibility is to retain locality but abandon measurement independence. In this way, quantum correlations can be obtained, offering the superdeterministic interpretation of QM. A prominent deterministic approach is the Cellular
Automaton Interpretation of 't Hooft \cite{tHooft:2007oio,tHooft:2006usj}, in which QM is regarded as an effective description of an underlying
deterministic dynamics and the Bell constraints are addressed by abandoning measurement
independence.


Importantly, however, the lack of measurement
independence does not select only quantum mechanics. As illustrated within our fundamental deterministic framework via the CHSH and tetrahedron Bell
constructions, a much larger space of correlations becomes
accessible, including correlations outside the quantum domain. 
Hence, a deterministic theory without measurement independence may well reproduce quantum correlations through
suitable correlations between the hidden variables and the questions being
asked. However, if measurement dependence is invoked to obtain quantum correlations
from a deterministic local theory, what physical principle selects the quantum
correlations from the much larger set that is then available? Why is QM picked? 

One may simply argue that `it is so, because we measure it to be
so: QM describes data'. Yet, requiring a superdeterministic theory
to reproduce quantum correlations does not explain why these
particular correlations emerge.

Summarizing, on the one hand, we have shown that measurement
independence may emerge quite naturally within a fully deterministic
description. On the other hand, abandoning it opens up a correlation
space much larger than the quantum one. Superdeterminism therefore
calls for a physical explanation not only of why measurement
independence is violated, but also of why this violation leads
precisely to the correlations predicted by quantum mechanics.

\bigskip

\textbf{Acknowledgments:} The author thanks M. Gazdzicki and L. Tinti for useful discussions.  This work
was supported by the Polish Minister of Science under the ‘Regional Excellence Initiative’
program (project RID/SP/0015/2024/01).
ChatGPT (OpenAI) was used to assist in discussing and refining the author's ideas, revising the text and language, and preparing figures. The scientific ideas, results, and conclusions are those of the author.

\appendix

\section{No-signalling and measurement (in)dependence}
\label{appA}

\noindent\textbf{A remark about probability update.}

First of all, let us clarify what signalling is not. Suppose that observer 2 acquires information about
the hidden variable $\lambda$, for instance finding $\lambda=\lambda_0$ (Bob has access to a hypothetical hidden-variable detector). The probability assigned by observer 2 to the
outcome of observer 1 may then change according to
\begin{equation}
p_{1}(a_{1}|q_{1})\longrightarrow p_{1}(a_{1}|q_{1},\lambda_0).
\end{equation}
The probability $p_{1}(a_{1}|q_{1})$ assigned locally by observer 1 is not
thereby changed. The former change represents only an update of the
information available to observer 2 and does not constitute a signal or a
physical influence on observer 1.

\bigskip
\noindent\textbf{Why no-signalling is not guaranteed within our framework.}

Next, we recall the usual definition of no-signalling. For two observers, it
requires that the probability distribution observed by one party does not
depend on the question asked by the other party. Explicitly: 
\begin{equation}
\sum_{a_{2}}p(a_{1},a_{2}|q_{1},q_{2})=\sum_{a_{2}}p(a_{1},a_{2}|q_{1}%
,q_{2}^{\prime})\qquad\forall\,a_{1},q_{1},q_{2},q_{2}^{\prime} \text{ ,}
\end{equation}
and similarly
\begin{equation}
\sum_{a_{1}}p(a_{1},a_{2}|q_{1},q_{2})=\sum_{a_{1}}p(a_{1},a_{2}|q_{1}%
^{\prime},q_{2})\qquad\forall\,a_{2},q_{2},q_{1},q_{1}^{\prime} \text{ .}
\end{equation}
Equivalently,
\begin{equation}
p_{1}(a_{1}|q_{1},q_{2})=p_{1}(a_{1}|q_{1}) \text{ , } p_{2}(a_{2}|q_{1}%
,q_{2})=p_{2}(a_{2}|q_{2}) \text{ .}
\end{equation}
For a measurement-independent Bell-local model,
\begin{equation}
p(a_{1},a_{2}|q_{1},q_{2})=\int d\lambda\,\Lambda(\lambda)p_{1}(a_{1}%
|q_{1},\lambda)p_{2}(a_{2}|q_{2},\lambda) \text{ ,}
\end{equation}
statistical no-signalling follows immediately. In fact, using that $p_2(1|q_2,\lambda) + p_2(-1|q_2,\lambda)=1$, we find: 
\begin{equation}
p(a_{1}|q_{1},q_{2})= p(a_{1},1|q_{1},q_{2})+p(a_{1},-1|q_{1},q_{2})=\int d\lambda\,\Lambda(\lambda)p_{1}(a_{1}%
|q_{1},\lambda) =p_1(a_1|q_1)\text{ ,}
\end{equation}
that is independent of $q_{2}$; analogously for the second observer.

The
situation is different when measurement independence is abandoned. In that
case,
\begin{equation}
p(a_{1},a_{2}|q_{1},q_{2})=\int d\lambda\,\rho(\lambda|q_{1},q_{2})p_{1}%
(a_{1}|q_{1},\lambda)p_{2}(a_{2}|q_{2},\lambda),
\end{equation}
and therefore
\begin{equation}
p(a_{1}|q_{1},q_{2})=\int d\lambda\,\rho(\lambda|q_{1},q_{2})p_{1}%
(a_{1}|q_{1},\lambda).
\end{equation}
Although the local response function $p_{1}(a_{1}|q_{1},\lambda)$ does not
depend on the remote question $q_{2}$, the distribution over which it is
averaged does. Hence, in general,
\begin{equation}
p(a_{1}|q_{1},q_{2})\neq p(a_{1}|q_{1},q_{2}^{\prime}),
\end{equation}
and analogously for the second observer. This statistical dependence should not, however, be
confused with a faster-than-light causal influence. In the deterministic
construction considered in this work, the local response functions have the form $R_{1}(a_{1},q_{1},\alpha,\lambda) $ and $R_{2}(a_{2},q_{2},\beta,\lambda)$, 
so that the response of observer 1 contains no dependence on $q_{2}$ and vice versa. The dependence of
the observed marginal distribution on the remote question may instead arise
from correlations already encoded in the underlying hidden variables; no physical signal needs to
propagate from one measurement region to the other. 

It is useful to stress that such a possible violation of statistical
no-signalling is not visible in the reduced correlation spaces considered
in the examples presented in the main text. For the CHSH case, only the
four pair correlations are retained, and each of them may take any value
in the interval $[-1,1]$. Moreover, every point of this four-correlator
space admits a statistically no-signalling realization. For dichotomic
outcomes $a_1,a_2=\pm1$, one may for instance choose
\begin{equation}
p(a_1,a_2|q_1,q_2)
=
\frac{1}{4}
\left(
1+a_1a_2E_{q_1q_2}
\right)
\text{ .}
\end{equation}
The one-observer marginals are then equal to $1/2$, independently of the
remote question. Hence, after projection onto the four CHSH correlators,
the full conditional-probability space and the no-signalling set have the
same image.

The same observation applies to the $(X,Y,Z)$ representation. The
complete reduced correlator space is the cube
\begin{equation}
-1\leq X\leq1,\qquad
-1\leq Y\leq1,\qquad
-1\leq Z\leq1
\text{ ,}
\end{equation}
and every point of this cube admits a no-signalling realization with
unbiased one-observer marginals. Consequently, also in this reduced
representation, the projection of the full probability space and the
projection of the no-signalling set coincide. The $(X,Y,Z)$ coordinates
alone therefore cannot reveal whether a particular underlying probability
distribution violates statistical no-signalling. That information is
contained in the one-observer marginals, which have been discarded in the
projection. To determine whether a particular microscopic realization is
statistically no-signalling, one must therefore return to the complete
conditional probabilities.

\bigskip
\noindent\textbf{The explicit models beyond the correlator projection.}

Our explicit deterministic models specify not only the pair correlators
but also the one-observer marginals, so their no-signalling properties
can be checked directly. Table~\ref{tab:MI-NS-models} summarizes these
properties for the original models. In the CHSH construction, direct evaluation gives
\begin{equation}
p_1(+1|2,1)=s \text{ , }\qquad
p_1(+1|2,2)=1-s \text{ .}
\label{eq:appendix-ns-chsh}
\end{equation}
Hence statistical no-signalling holds only at $s=1/2$.
For the discrete twin models, cases~1 and~3 satisfy measurement
independence and are therefore no-signalling. case~2 is also
no-signalling, despite measurement dependence: whenever a question
occurs, its answer is fixed as $+1,-1,+1$ for questions $1,2,3$,
respectively, independently of the remote question. In contrast,
\begin{equation}
\begin{aligned}
\text{case 4:}\quad &p_1(+1|2,1)=\frac14 \text{ , }\qquad
p_1(+1|2,3)=\frac12 \text{ ,}\\
\text{case 5:}\quad &p_1(+1|2,1)=0 \text{ , }\qquad
p_1(+1|2,3)=1 \text{ .}
\end{aligned}
\label{eq:appendix-ns-xyz}
\end{equation}
Thus, attaining quantum-boundary correlators, as in the CHSH example
at $s=1-\sin(\pi/8)$ and in Case~4, does not mean that the original
models reproduce the corresponding full quantum probabilities.

\begin{table}[ht]
\centering
\small
\renewcommand{\arraystretch}{1.15}
\begin{tabular}{lccc}
\hline
Model & $S$ or $(X,Y,Z)$ & MI & NS \\
\hline
CHSH: $s=1/2$ & $2$ & Yes & Yes \\
CHSH: $s=1-\sin(\pi/8)$ & $2\sqrt{2}$ & No & No \\
CHSH: $s=1$ & $4$ & No & No \\
\hline
Case 1 & $(1,1,1)$ & Yes & Yes \\
Case 2 & $(-1,1,-1)$ & No & Yes \\
Case 3 & $(1/3,-1/3,-1)$ & Yes & Yes \\
Case 4 & $(-1/2,-1/2,-1/2)$ & No & No \\
Case 5 & $(-1,-1,-1)$ & No & No \\
\hline
\end{tabular}
\caption{Measurement independence (MI) and statistical no-signalling
(NS) for the original deterministic models. The NS column concerns
the full conditional probabilities, not merely their correlator
projections. The shared-sign extension below makes every row
no-signalling without changing the MI status or the correlators.}
\label{tab:MI-NS-models}
\end{table}

\bigskip
\noindent\textbf{Recovery of no-signalling without changing the correlators.}

The no-signalling completion discussed above can also be realized
within our deterministic microscopic framework. Introduce an additional
shared binary label $\tau=\pm1$ with equal ensemble probabilities,
independent of $(\alpha,\beta,\lambda)$.
Keep the question-selection rules unchanged and replace the answers by
\begin{equation}
\widetilde a_1=\tau a_1 \text{ , }\qquad
\widetilde a_2=\tau a_2 \text{ , }\qquad
\widetilde a_1\widetilde a_2=a_1a_2 \text{ .}
\label{eq:appendix-shared-sign}
\end{equation}
The extended model remains deterministic at fixed
$(\alpha,\beta,\widetilde\lambda)$, where
$\widetilde\lambda=(\lambda,\tau)$, and its response functions remain
local. The equal weights of $\tau$ describe the ensemble of runs,
not an indeterministic microscopic evolution.

Writing $\widetilde p$ for the conditional distribution of the new
answers, averaging over $\tau$ gives
\begin{equation}
\widetilde p(a_1,a_2|q_1,q_2)
=\frac12\left[p(a_1,a_2|q_1,q_2)
+p(-a_1,-a_2|q_1,q_2)\right]
=\frac14\left[1+a_1a_2E_{q_1q_2}\right] \text{ .}
\label{eq:appendix-sign-ns}
\end{equation}
Upon summing over the answer of either observer, we obtain
\begin{equation}
\widetilde p_1(a_1|q_1,q_2)=\frac12
\text{ , }\qquad
\widetilde p_2(a_2|q_1,q_2)=\frac12
\text{ .}
\end{equation}
Thus, both answers at each location occur with equal probability,
independently of the questions. Statistical no-signalling is therefore
realized. At the same time, all pair correlators, and hence $S$ and
$(X,Y,Z)$, are unchanged. The exact-twin property is also preserved,
since equal answers remain equal under a simultaneous sign reversal.

This extension leaves measurement independence, or its violation,
unchanged. Indeed, since the questions do not depend on $\tau$,
\begin{equation}
\widetilde\rho(\lambda,\tau|q_1,q_2)
=\frac12\rho(\lambda|q_1,q_2) \text{ , }\qquad
\widetilde\Lambda(\lambda,\tau)=\frac12\Lambda(\lambda) \text{ .}
\label{eq:appendix-sign-rho}
\end{equation}
Thus, any original measurement dependence remains.

In particular, in the $S=4$ example, the answers coincide for the
question pairs $(1,1)$, $(1,2)$, and $(2,1)$ and are opposite for
the pair $(2,2)$. In the extended model, the two allowed answer
pairs for each pair of questions occur with probability $1/2$ each.
This is precisely a PR box \cite{Popescu:1994kjy,Scarani:2006sob}.
Similarly, Case~5 becomes a no-signalling exact-twin realization
of $(-1,-1,-1)$.

Measurement dependence and statistical no-signalling can thus
coexist, as also illustrated by Hall's singlet model
\cite{Hall:2010zzf}. Imposing no-signalling does not by itself
select the quantum set from the larger correlation space accessible
without measurement independence.

\section{Dictionary of probability functions}
\label{app:probability_dictionary}

This appendix collects the probability functions used throughout the
paper and summarizes their relations. It is intended as a dictionary to
which the reader may refer when moving between the microscopic ontic
description and the different ensemble-averaged levels.

For notational economy, the same symbols $p_1$, $p_2$, and $p$ are used
at different levels of the construction. Their arguments identify the
quantity under consideration. In particular, an argument such as
$\lambda$ may indicate that $\lambda$ is held fixed; it does not imply
that the ensemble density of $\lambda$ has already been included.

Throughout this appendix $a_1,a_2=\pm1$,
and the sums over $q_1$ and $q_2$ extend over all possible questions at
the corresponding site. In the examples of the main text,
$q_1,q_2=1,2,3$, except in the CHSH subsection, where
$q_1,q_2=1,2$.

The two levels of the construction are summarized as follows:
\begin{center}
\begin{tabular}{|p{0.25\textwidth}|p{0.62\textwidth}|}
\hline
\textbf{Framework} & \textbf{Primitive input functions}\\
\hline
General ensemble &
$R_1(a_1,q_1,\alpha,\lambda)$,
$R_2(a_2,q_2,\beta,\lambda)$, and
$g(\alpha,\beta,\lambda)$
\\
\hline
Factorized ensemble &
$R_1(a_1,q_1,\alpha,\lambda)$,
$R_2(a_2,q_2,\beta,\lambda)$,
$A(\alpha)$, $B(\beta)$, and $\Lambda(\lambda)$
\\
\hline
\end{tabular}
\end{center}
All other quantities listed below are obtained from these functions by
summing, integrating, or conditioning.

\subsection{General ensemble without factorization}

We first consider the general case
\begin{equation}
g(\alpha,\beta,\lambda)
\neq
A(\alpha)B(\beta)\Lambda(\lambda)
\end{equation}
in which only the normalized joint ensemble distribution
\begin{equation}
g(\alpha,\beta,\lambda)\geq0,
\qquad
\int d\alpha\,d\beta\,d\lambda\,
g(\alpha,\beta,\lambda)=1
\end{equation}
is assumed.
The local marginal ensemble distributions are
\begin{equation}
g_1(\alpha,\lambda)
=
\int d\beta\,g(\alpha,\beta,\lambda),
\qquad
g_2(\beta,\lambda)
=
\int d\alpha\,g(\alpha,\beta,\lambda).
\label{app:g1g2}
\end{equation}

The ontic response functions satisfy
\begin{equation}
R_i(a_i,q_i,\ldots)=0\ \text{or}\ 1,
\end{equation}
and, for every fixed microscopic state,
\begin{equation}
\sum_{a_1,q_1}
R_1(a_1,q_1,\alpha,\lambda)=1,
\qquad
\sum_{a_2,q_2}
R_2(a_2,q_2,\beta,\lambda)=1.
\label{app:ontic_normalization}
\end{equation}

The local deterministic construction assumes
\begin{equation}
R(a_1,q_1,a_2,q_2,\alpha,\beta,\lambda)
=
R_1(a_1,q_1,\alpha,\lambda)
R_2(a_2,q_2,\beta,\lambda).
\label{app:ontic_factorization}
\end{equation}

\subsubsection{Single-observer functions}

The functions for observer 1 are collected in
Table~\ref{tab:general_single}. The corresponding expressions for
observer 2 are obtained through
\begin{equation}
1\longleftrightarrow2,
\qquad
\alpha\longleftrightarrow\beta,
\qquad
g_1\longleftrightarrow g_2.
\end{equation}

\renewcommand{\arraystretch}{1.55}
\begin{longtable}{|p{0.22\textwidth}|p{0.48\textwidth}|p{0.22\textwidth}|}
\caption{Single-observer functions in the general, nonfactorized
framework.}
\label{tab:general_single}
\\
\hline
\textbf{Quantity} & \textbf{Definition} & \textbf{Meaning}\\
\hline
\endfirsthead

\hline
\textbf{Quantity} & \textbf{Definition} & \textbf{Meaning}\\
\hline
\endhead

Ontic complete event
&
\[
p_1(a_1,q_1,\alpha,\lambda)
=
R_1(a_1,q_1,\alpha,\lambda)
\]
&
Microscopic realization of the pair $(a_1,q_1)$; it is either zero or
one.
\\
\hline

Microscopic question support
&
\[
p_1(q_1,\alpha,\lambda)
=
\sum_{a_1=\pm1}
p_1(a_1,q_1,\alpha,\lambda)
\]
\[
=
R_1(1,q_1,\alpha,\lambda)
+
R_1(-1,q_1,\alpha,\lambda)
\]
&
Zero--one indicator that question $q_1$ occurs at the microscopic state
$(\alpha,\lambda)$.
\\
\hline

Microscopic answer support
&
\[
p_1(a_1,\alpha,\lambda)
=
\sum_{q_1}
p_1(a_1,q_1,\alpha,\lambda)
\]
&
Zero--one indicator that the microscopic answer is $a_1$, irrespective
of the question.
\\
\hline

Deterministic question function
&
\[
q_1^{\rm det}(\alpha,\lambda)=q_1
\quad\Longleftrightarrow\quad
p_1(q_1,\alpha,\lambda)=1
\]
&
Question realized at the microscopic state $(\alpha,\lambda)$.
\\
\hline

Deterministic answer function
&
\[
a_1^{\rm det}(\alpha,\lambda)=a_1
\quad\Longleftrightarrow\quad
p_1(a_1,\alpha,\lambda)=1
\]
&
Answer realized at the microscopic state $(\alpha,\lambda)$.
\\
\hline

Microscopic conditional answer
&
\[
p_1(a_1|q_1,\alpha,\lambda)
=
\frac{
p_1(a_1,q_1,\alpha,\lambda)
}{
p_1(q_1,\alpha,\lambda)
}
\]
&
Conditional answer at fixed $(\alpha,\lambda)$. It is defined on the
support where $p_1(q_1,\alpha,\lambda)=1$.
\\
\hline

Ensemble probability of $(a_1,q_1)$
&
\[
p_1(a_1,q_1)
=
\int d\alpha\,d\lambda\,
p_1(a_1,q_1,\alpha,\lambda)
g_1(\alpha,\lambda)
\]
\[
=
\int d\alpha\,d\beta\,d\lambda\,
p_1(a_1,q_1,\alpha,\lambda)
g(\alpha,\beta,\lambda)
\]
&
Observed probability of the complete local event $(a_1,q_1)$.
\\
\hline

Question probability
&
\[
p_1(q_1)
=
\sum_{a_1=\pm1}p_1(a_1,q_1)
\]
\[
=
\int d\alpha\,d\lambda\,
p_1(q_1,\alpha,\lambda)
g_1(\alpha,\lambda)
\]
\[
=
\int d\alpha\,d\beta\,d\lambda\,
p_1(q_1,\alpha,\lambda)
g(\alpha,\beta,\lambda)
\]
&
Overall probability that question $q_1$ occurs.
\\
\hline

Answer probability
&
\[
p_1(a_1)
=
\sum_{q_1}p_1(a_1,q_1)
\]
\[
=
\int d\alpha\,d\lambda\,
p_1(a_1,\alpha,\lambda)
g_1(\alpha,\lambda)
\]
&
Overall probability of answer $a_1$, irrespective of the question.
\\
\hline

Observed conditional answer
&
\[
p_1(a_1|q_1)
=
\frac{p_1(a_1,q_1)}{p_1(q_1)}
\]
&
Probability of obtaining $a_1$ given that $q_1$ occurs.
\\
\hline

Total local probability
&
\[
p_1
=
\sum_{a_1=\pm1}p_1(a_1)
=
\sum_{a_1,q_1}p_1(a_1,q_1)
=
1
\]
&
Normalization of all possible local events.
\\
\hline
\end{longtable}

The local identities
\begin{equation}
\sum_{q_1}p_1(q_1,\alpha,\lambda)=1,
\qquad
\sum_{a_1=\pm1}p_1(a_1,\alpha,\lambda)=1
\end{equation}
hold at every microscopic state $(\alpha,\lambda)$.

\subsubsection{Joint functions}

The joint functions are summarized in
Table~\ref{tab:general_joint}.

\begin{longtable}{|p{0.22\textwidth}|p{0.50\textwidth}|p{0.20\textwidth}|}
\caption{Joint functions in the general, nonfactorized framework.}
\label{tab:general_joint}
\\
\hline
\textbf{Quantity} & \textbf{Definition} & \textbf{Meaning}\\
\hline
\endfirsthead

\hline
\textbf{Quantity} & \textbf{Definition} & \textbf{Meaning}\\
\hline
\endhead

Ontic joint complete event
&
\[
\begin{aligned}
p(a_1,q_1,a_2,q_2,\alpha,\beta,\lambda)
&=
R_1(a_1,q_1,\alpha,\lambda)
\\
&\quad\times
R_2(a_2,q_2,\beta,\lambda)
\end{aligned}
\]
&
Microscopic realization of the two complete local events; it is zero or
one.
\\
\hline

Microscopic joint question support
&
\[
p(q_1,q_2,\alpha,\beta,\lambda)
=
\sum_{a_1,a_2}
p(a_1,q_1,a_2,q_2,\alpha,\beta,\lambda)
\]
\[
=
p_1(q_1,\alpha,\lambda)
p_2(q_2,\beta,\lambda)
\]
&
Zero--one indicator that the pair $(q_1,q_2)$ occurs at the microscopic state $(\alpha,\beta,\lambda)$.
\\
\hline

Microscopic joint answer support
&
\[
p(a_1,a_2,\alpha,\beta,\lambda)
=
\sum_{q_1,q_2}
p(a_1,q_1,a_2,q_2,\alpha,\beta,\lambda)
\]
\[
=
p_1(a_1,\alpha,\lambda)
p_2(a_2,\beta,\lambda)
\]
&
Zero--one indicator for the answer pair $(a_1,a_2)$ at the microscopic state $(\alpha,\beta,\lambda)$.
\\
\hline

Microscopic conditional answers
&
\[
p(a_1,a_2|q_1,q_2,\alpha,\beta,\lambda)
=
\frac{
p(a_1,q_1,a_2,q_2,\alpha,\beta,\lambda)
}{
p(q_1,q_2,\alpha,\beta,\lambda)
}
\]
\[
=
p_1(a_1|q_1,\alpha,\lambda)
p_2(a_2|q_2,\beta,\lambda)
\]
&
Bell factorization at the level of the complete microscopic state.
Defined on the support of $(q_1,q_2)$.
\\
\hline

Ensemble probability of the complete pair
&
\[
\begin{aligned}
p(a_1,q_1,a_2,q_2)
&=
\int d\alpha\,d\beta\,d\lambda\,
p(a_1,q_1,a_2,q_2,\alpha,\beta,\lambda)
\\
&\qquad\times g(\alpha,\beta,\lambda)
\text{ .}
\end{aligned}
\]
&
Observed probability of the two complete events.
\\
\hline

Joint question probability
&
\[
p(q_1,q_2)
=
\sum_{a_1,a_2}
p(a_1,q_1,a_2,q_2)
\]
\[
=
\int d\alpha\,d\beta\,d\lambda\,
p_1(q_1,\alpha,\lambda)
p_2(q_2,\beta,\lambda)
g(\alpha,\beta,\lambda)
\]
&
Probability that the question pair $(q_1,q_2)$ occurs.
\\
\hline

Joint answer probability
&
\[
p(a_1,a_2)
=
\sum_{q_1,q_2}
p(a_1,q_1,a_2,q_2)
\]
\[
=
\int d\alpha\,d\beta\,d\lambda\,
p_1(a_1,\alpha,\lambda)
p_2(a_2,\beta,\lambda)
g(\alpha,\beta,\lambda)
\]
&
Probability of the answer pair, irrespective of the questions.
\\
\hline

Conditional answer probability
&
\[
p(a_1,a_2|q_1,q_2)
=
\frac{
p(a_1,q_1,a_2,q_2)
}{
p(q_1,q_2)
}
\]
&
Probability of the answer pair conditioned on the question pair.
\\
\hline

Question-conditioned hidden-label distribution
&
\[
\rho(\alpha,\beta,\lambda|q_1,q_2)
=
\frac{
p_1(q_1,\alpha,\lambda)
p_2(q_2,\beta,\lambda)
}{
p(q_1,q_2)
}
g(\alpha,\beta,\lambda)
\]
&
Distribution of the complete hidden state in the subensemble selected
by $(q_1,q_2)$.
\\
\hline

Conditioned distribution of the shared label
&
\[
\rho(\lambda|q_1,q_2)
=
\int d\alpha\,d\beta\,
\rho(\alpha,\beta,\lambda|q_1,q_2)
\]
&
Marginal distribution of the shared label after conditioning on the questions.
\\
\hline

Integral representation of the conditional answers
&
\[
\begin{aligned}
p(a_1,a_2|q_1,q_2)
&=
\int d\alpha\,d\beta\,d\lambda\,
p_1(a_1|q_1,\alpha,\lambda)
\\
&\qquad\times
p_2(a_2|q_2,\beta,\lambda)\,
\rho(\alpha,\beta,\lambda|q_1,q_2)
\text{ .}
\end{aligned}
\]
&
General Bell-factorized response averaged with the
question-conditioned hidden-state distribution.
\\
\hline

Observed one-site conditional marginals
&
\[
p_1(a_1|q_1,q_2)
=
\sum_{a_2}
p(a_1,a_2|q_1,q_2),
\]
\[
p_2(a_2|q_1,q_2)
=
\sum_{a_1}
p(a_1,a_2|q_1,q_2)
\]
&
Quantities entering the statistical no-signalling conditions.
\\
\hline
\end{longtable}

All further marginal probabilities follow by summing over discrete
answers and questions or by integrating over hidden labels.

\paragraph{Remark on probabilities at fixed \(\lambda\).}

For a general ensemble, averaging over $\alpha$ at fixed $\lambda$
uses the conditional local distribution $g_1(\alpha|\lambda)$,
which may itself depend on $\lambda$. In the factorized framework
of Sec.~3, this distribution reduces to $A(\alpha)$.

One may, if desired, first define the marginal density of the shared
label
\begin{equation}
\Lambda_g(\lambda)
=
\int d\alpha\,d\beta\,
g(\alpha,\beta,\lambda)
\end{equation}
and the conditional local ensemble
\begin{equation}
g_1(\alpha|\lambda)
=
\frac{g_1(\alpha,\lambda)}{\Lambda_g(\lambda)}
\end{equation}
whenever $\Lambda_g(\lambda)>0$. A conditional probability at fixed
$\lambda$ may then be constructed as
\begin{equation}
p_1(q_1|\lambda)
=
\int d\alpha\,
p_1(q_1,\alpha,\lambda)
g_1(\alpha|\lambda).
\end{equation}

Here $g_1(\alpha|\lambda)$ is determined by the original ensemble
distribution $g$ and is not an additional independent input.
In the factorized framework, $g_1(\alpha|\lambda)=A(\alpha)$,
so the conditional probability defined above coincides with the
quantity denoted by $p_1(q_1,\lambda)$ in Sec.~3.

Likewise,
\begin{equation}
\int d\alpha\,
p_1(q_1,\alpha,\lambda)
g_1(\alpha,\lambda)
\end{equation}
is a joint density in $(q_1,\lambda)$ that already contains the
marginal weight of $\lambda$. To avoid confusing these different
objects, this joint density is not denoted by $p_1(q_1,\lambda)$ in the
main text.

\subsection{Factorized ensemble}

We now assume
\begin{equation}
g(\alpha,\beta,\lambda)
=
A(\alpha)B(\beta)\Lambda(\lambda),
\label{app:factorized_g}
\end{equation}
with
\begin{equation}
\int d\alpha\,A(\alpha)
=
\int d\beta\,B(\beta)
=
\int d\lambda\,\Lambda(\lambda)
=
1.
\end{equation}

The complete specification now consists of the five functions
\begin{equation}
R_1,
\qquad
R_2,
\qquad
A,
\qquad
B,
\qquad
\Lambda.
\end{equation}
The local hidden-label distributions reduce to
\begin{equation}
g_1(\alpha,\lambda)
=
A(\alpha)\Lambda(\lambda),
\qquad
g_2(\beta,\lambda)
=
B(\beta)\Lambda(\lambda).
\end{equation}

In this framework one can average over the local resource while keeping
the shared label fixed. This leads to the quantities
$p_1(\ldots,\lambda)$ and $p_2(\ldots,\lambda)$ used in Sec.~3.
The density $\Lambda(\lambda)$ is not included in these quantities; it
is inserted only in the final averaging over $\lambda$.

\subsubsection{Single-observer functions}

\begin{longtable}{|p{0.22\textwidth}|p{0.50\textwidth}|p{0.20\textwidth}|}
\caption{Single-observer functions in the factorized framework; $p_1(q_1,\lambda)>0$ is assumed.}
\label{tab:factorized_single}
\\
\hline
\textbf{Quantity} & \textbf{Definition} & \textbf{Meaning}\\
\hline
\endfirsthead

\hline
\textbf{Quantity} & \textbf{Definition} & \textbf{Meaning}\\
\hline
\endhead

Ontic complete event
&
\[
p_1(a_1,q_1,\alpha,\lambda)
=
R_1(a_1,q_1,\alpha,\lambda)
\]
&
Microscopic zero--one response.
\\
\hline

Microscopic question support
&
\[
p_1(q_1,\alpha,\lambda)
=
\sum_{a_1=\pm1}
R_1(a_1,q_1,\alpha,\lambda)
\]
&
Microscopic zero--one question-selection function.
\\
\hline

Microscopic answer support
&
\[
p_1(a_1,\alpha,\lambda)
=
\sum_{q_1}
R_1(a_1,q_1,\alpha,\lambda)
\]
&
Microscopic zero--one answer function.
\\
\hline

Complete event at fixed \(\lambda\)
&
\[
p_1(a_1,q_1,\lambda)
=
\int d\alpha\,
A(\alpha)
R_1(a_1,q_1,\alpha,\lambda)
\]
&
Probability of $(a_1,q_1)$ after averaging over $\alpha$ at fixed
$\lambda$.
\\
\hline

Question probability at fixed \(\lambda\)
&
\[
p_1(q_1,\lambda)
=
\sum_{a_1=\pm1}
p_1(a_1,q_1,\lambda)
\]
\[
=
\int d\alpha\,
A(\alpha)
p_1(q_1,\alpha,\lambda)
\]
&
Probability that $q_1$ occurs after averaging over the local resource
at fixed $\lambda$.
\\
\hline

Answer probability at fixed \(\lambda\)
&
\[
p_1(a_1,\lambda)
=
\sum_{q_1}
p_1(a_1,q_1,\lambda)
\]
\[
=
\int d\alpha\,
A(\alpha)
p_1(a_1,\alpha,\lambda)
\]
&
Probability of answer $a_1$ at fixed $\lambda$, irrespective of the
question.
\\
\hline

Conditional answer at fixed \(\lambda\)
&
\[
p_1(a_1|q_1,\lambda)
=
\frac{
p_1(a_1,q_1,\lambda)
}{
p_1(q_1,\lambda)
}
\]
&
Probability of answer $a_1$ given $(q_1,\lambda)$.
\\
\hline

Conditional mean answer
&
\[
\overline a_{1,q_1}(\lambda)
=
\sum_{a_1=\pm1}
a_1p_1(a_1|q_1,\lambda)
\]
&
Quantity used in the CHSH and $(X,Y,Z)$ correlators.
\\
\hline

Fully averaged complete event
&
\[
p_1(a_1,q_1)
=
\int d\lambda\,
\Lambda(\lambda)
p_1(a_1,q_1,\lambda)
\]
&
Overall probability of $(a_1,q_1)$.
\\
\hline

Fully averaged question probability
&
\[
p_1(q_1)
=
\int d\lambda\,
\Lambda(\lambda)
p_1(q_1,\lambda)
\]
&
Overall probability of question $q_1$.
\\
\hline

Fully averaged answer probability
&
\[
p_1(a_1)
=
\int d\lambda\,
\Lambda(\lambda)
p_1(a_1,\lambda)
=
\sum_{q_1}p_1(a_1,q_1)
\]
&
Overall probability of answer $a_1$.
\\
\hline

Observed conditional answer
&
\[
p_1(a_1|q_1)
=
\frac{p_1(a_1,q_1)}{p_1(q_1)}
\]
&
Observed answer probability conditioned only on the local question.
\\
\hline

Normalizations
&
\[
\sum_{a_1,q_1}
p_1(a_1,q_1,\lambda)=1
\quad\forall\lambda,
\]
\[
\sum_{q_1}p_1(q_1,\lambda)=1,
\qquad
\sum_{a_1}p_1(a_1,\lambda)=1,
\]
\[
\sum_{a_1,q_1}p_1(a_1,q_1)=1
\]
&
Normalization at fixed $\lambda$ and after full averaging.
\\
\hline
\end{longtable}

All corresponding expressions for observer 2 are obtained by replacing
\begin{equation}
1\longrightarrow2,
\qquad
\alpha\longrightarrow\beta,
\qquad
A\longrightarrow B.
\end{equation}

\subsubsection{Joint functions}

\begin{longtable}{|p{0.22\textwidth}|p{0.50\textwidth}|p{0.20\textwidth}|}
\caption{Joint functions in the factorized framework.}
\label{tab:factorized_joint}
\\
\hline
\textbf{Quantity} & \textbf{Definition} & \textbf{Meaning}\\
\hline
\endfirsthead

\hline
\textbf{Quantity} & \textbf{Definition} & \textbf{Meaning}\\
\hline
\endhead

Complete pair at fixed \(\lambda\)
&
\[
p(a_1,q_1,a_2,q_2,\lambda)
=
p_1(a_1,q_1,\lambda)
p_2(a_2,q_2,\lambda)
\]
&
Probability of the two complete events after averaging over the local
resources at fixed $\lambda$.
\\
\hline

Question pair at fixed \(\lambda\)
&
\[
p(q_1,q_2,\lambda)
=
\sum_{a_1,a_2}
p(a_1,q_1,a_2,q_2,\lambda)
\]
\[
=
p_1(q_1,\lambda)
p_2(q_2,\lambda)
\]
&
Probability of the question pair at fixed $\lambda$.
\\
\hline

Answer pair at fixed \(\lambda\)
&
\[
p(a_1,a_2,\lambda)
=
\sum_{q_1,q_2}
p(a_1,q_1,a_2,q_2,\lambda)
\]
\[
=
p_1(a_1,\lambda)
p_2(a_2,\lambda)
\]
&
Probability of the answer pair at fixed $\lambda$.
\\
\hline

Conditional answers at fixed \(\lambda\)
&
\[
p(a_1,a_2|q_1,q_2,\lambda)
=
\frac{
p(a_1,q_1,a_2,q_2,\lambda)
}{
p(q_1,q_2,\lambda)
}
\]
\[
=
p_1(a_1|q_1,\lambda)
p_2(a_2|q_2,\lambda)
\]
&
Bell factorization with respect to the shared hidden variable.
\\
\hline

Fully averaged complete pair
&
\[
p(a_1,q_1,a_2,q_2)
=
\int d\lambda\,
\Lambda(\lambda)
p_1(a_1,q_1,\lambda)
p_2(a_2,q_2,\lambda)
\]
&
Overall probability of the two complete events.
\\
\hline

Fully averaged question pair
&
\[
p(q_1,q_2)
=
\int d\lambda\,
\Lambda(\lambda)
p_1(q_1,\lambda)
p_2(q_2,\lambda)
\]
&
Overall probability that the question pair occurs.
\\
\hline

Fully averaged answer pair
&
\[
p(a_1,a_2)
=
\int d\lambda\,
\Lambda(\lambda)
p_1(a_1,\lambda)
p_2(a_2,\lambda)
\]
&
Overall answer-pair probability.
\\
\hline

Question-conditioned shared-label distribution
&
\[
\rho(\lambda|q_1,q_2)
=
\frac{
p_1(q_1,\lambda)
p_2(q_2,\lambda)
\Lambda(\lambda)
}{
p(q_1,q_2)
}
\]
\[
=
\frac{
p_1(q_1,\lambda)p_2(q_2,\lambda)
}{
\int d\lambda'\,
p_1(q_1,\lambda')
p_2(q_2,\lambda')
\Lambda(\lambda')
}
\Lambda(\lambda)
\]
&
Distribution of $\lambda$ in the subensemble selected by
$(q_1,q_2)$.
\\
\hline

Final conditional answer probability
&
\[
p(a_1,a_2|q_1,q_2)
=
\int d\lambda\,
\rho(\lambda|q_1,q_2)
\]
\[
{}\times
p_1(a_1|q_1,\lambda)
p_2(a_2|q_2,\lambda)
\]
&
General measurement-dependent Bell-factorized representation.
\\
\hline

One-site conditional marginals
&
\[
p_1(a_1|q_1,q_2)
=
\int d\lambda\,
\rho(\lambda|q_1,q_2)
p_1(a_1|q_1,\lambda),
\]
\[
p_2(a_2|q_1,q_2)
=
\int d\lambda\,
\rho(\lambda|q_1,q_2)
p_2(a_2|q_2,\lambda)
\]
&
Quantities relevant for statistical no-signalling.
\\
\hline
\end{longtable}

As discussed in Sec.~3, factorization of the ensemble distribution
does not by itself imply measurement independence or independence
of the two questions. Within the factorized framework, statistical
question-selection independence is sufficient to recover both.
Microscopic independence provides a sufficient, but not necessary,
realization of this condition.

Finally, the correlators used in Sec.~4 are obtained from the
conditional mean answers listed in Table~\ref{tab:factorized_single} as
\begin{equation}
E_{q_1q_2}
=
\int d\lambda\,
\rho(\lambda|q_1,q_2)
\overline a_{1,q_1}(\lambda)
\overline a_{2,q_2}(\lambda)
\text{ .}
\end{equation}
Thus, every probability and correlator used in the main text is
derived from the primitive response functions and ensemble
distributions listed at the beginning of this appendix.

\bibliographystyle{unsrt}    
\bibliography{sample}

@article{Bell:1964kc,
    author = "Bell, J. S.",
    title = {On the {Einstein}-{Podolsky}-{Rosen} paradox},
    reportNumber = "RX-1376",
    doi = "10.1103/PhysicsPhysiqueFizika.1.195",
    journal = "Physics Physique Fizika",
    volume = "1",
    pages = "195--200",
    year = "1964"
}

@article{Bell:1975uz,
    author = "Bell, J. S.",
    editor = "Bell, M. and Gottfried, K. and Veltman, M. J. G.",
    title = {{The theory of local beables}},
    reportNumber = "CERN-TH-2053",
    journal = "Dialectica",
    volume = "39",
    pages = "86--96",
    year = "1985",
    number = "2"
}

@article{Alford:2015xpa,
    author = "Alford, M. G.",
    title = {Ghostly action at a distance: a non-technical explanation of the {Bell} inequality},
    eprint = "1506.02179",
    archivePrefix = "arXiv",
    primaryClass = "quant-ph",
    doi = "10.1119/1.4945408",
    journal = "Am. J. Phys.",
    volume = "84",
    pages = "448--457",
    year = "2016",
    note = "{arXiv:1506.02179 [quant-ph]}"
}

@article{tHooft:2007oio,
    author = "'t Hooft, G.",
    title = "{The Free-Will Postulate in Quantum Mechanics}",
    eprint = "quant-ph/0701097",
    archivePrefix = "arXiv",
    reportNumber = "ITP-UU-07/4, SPIN-07/4, ITP-UU-07/4, SPIN-07/4",
    month = "1",
    year = "2007",
    note = "{arXiv:quant-ph/0701097}"
}

@article{Brunner:2013est,
    author = "Brunner, N. and Cavalcanti, D. and Pironio, S. and Scarani, V. and Wehner, S.",
    title = {{Bell nonlocality}},
    eprint = "1303.2849",
    archivePrefix = "arXiv",
    primaryClass = "quant-ph",
    doi = "10.1103/RevModPhys.86.419",
    journal = "Rev. Mod. Phys.",
    volume = "86",
    pages = "419--478",
    year = "2014",
    note = "{arXiv:1303.2849 [quant-ph]}"
}

@article{Tsirelson:1980,
  author = {Tsirelson, B. S.},
  title = {Quantum generalizations of {Bell's} inequality},
  journal = {Letters in Mathematical Physics},
  volume = {4},
  pages = {93--100},
  year = {1980},
  doi = {10.1007/BF00417500}
}

@article{Popescu:1994kjy,
    author = "Popescu, S. and Rohrlich, D.",
    title = "{Quantum nonlocality as an axiom}",
    doi = "10.1007/BF02058098",
    journal = "Found. Phys.",
    volume = "24",
    number = "3",
    pages = "379--385",
    year = "1994"
}

@article{Aspect:1982,
  author = {Aspect, A. and Dalibard, J. and Roger, G.},
  title = {Experimental Test of {Bell's} Inequalities Using Time-Varying Analyzers},
  journal = {Phys. Rev. Lett.},
  volume = {49},
  pages = {1804--1807},
  year = {1982},
    doi = "10.1103/PhysRevLett.49.1804"
}

@article{Hensen:2015,
  author = {Hensen, B. and others},
  title = {Loophole-Free {Bell} Inequality Violation Using Electron Spins Separated by 1.3 Kilometres},
  journal = {Nature},
  volume = {526},
  pages = {682--686},
  year = {2015},
    eprint = "1508.05949",
    archivePrefix = "arXiv",
    primaryClass = "quant-ph",
    doi = "10.1038/nature15759",
    number = "7575",
    note = "{arXiv:1508.05949 [quant-ph]}"
}

@article{Silagadze:2009mi,
    author = "Silagadze, Z. K.",
    title = "{Schrodinger's cat versus Darwin}",
    eprint = "0903.5539",
    archivePrefix = "arXiv",
    primaryClass = "physics.soc-ph",
    journal = "Electron. J. Theor. Phys.",
    volume = "7",
    number = "24",
    pages = "1--56",
    year = "2010",
    note = "{arXiv:0903.5539 [physics.soc-ph]}"
}

@article{Hossenfelder:2019shy,
    author = "Hossenfelder, S. and Palmer, T. N.",
    title = "{Rethinking Superdeterminism}",
    eprint = "1912.06462",
    archivePrefix = "arXiv",
    primaryClass = "quant-ph",
    doi = "10.3389/fphy.2020.00139",
    journal = "Front. in Phys.",
    volume = "8",
    pages = "139",
    year = "2020",
    note = "{arXiv:1912.06462 [quant-ph]}"
}

@article{Giacosa:2014kay,
    author = "Giacosa, F.",
    title = "{On unitary evolution and collapse in Quantum Mechanics}",
    eprint = "1406.2344",
    archivePrefix = "arXiv",
    primaryClass = "quant-ph",
    doi = "10.12743/quanta.v3i1.26",
    journal = "Quanta",
    volume = "3",
    pages = "156--170",
    year = "2014",
    note = "{arXiv:1406.2344 [quant-ph]}"
}

@article{Bassi:2003gd,
    author = "Bassi, A. and Ghirardi, G.",
    title = "{Dynamical reduction models}",
    eprint = "quant-ph/0302164",
    archivePrefix = "arXiv",
    doi = "10.1016/S0370-1573(03)00103-0",
    journal = "Phys. Rept.",
    volume = "379",
    pages = "257--426",
    year = "2003",
    note = "{arXiv:quant-ph/0302164}"
}

@incollection{Kaiser:2020fut,
    author = "Kaiser, David I.",
    title = "{Tackling Loopholes in Experimental Tests of Bell's Inequality}",
    booktitle = "{The Oxford Handbook of the History of Quantum Interpretations}",
    editor = "Freire, Olival",
    publisher = "Oxford University Press",
    pages = "339--370",
    year = "2022",
    eprint = "2011.09296",
    archivePrefix = "arXiv",
    primaryClass = "quant-ph",
    reportNumber = "MIT-CTP/5257",
    doi = "10.1093/oxfordhb/9780198844495.013.0014",
    note = "{arXiv:2011.09296 [quant-ph]}"
}

@article{Larsson:2014rzp,
    author = "Larsson, J.",
    title = "{Loopholes in {Bell} inequality tests of local realism}",
    eprint = "1407.0363",
    archivePrefix = "arXiv",
    primaryClass = "quant-ph",
    doi = "10.1088/1751-8113/47/42/424003",
    journal = "J. Phys. A",
    volume = "47",
    number = "42",
    pages = "424003",
    year = "2014",
    note = "{arXiv:1407.0363 [quant-ph]}"
}

@article{Hall:2010zzf,
    author = "Hall, M. J. W.",
    title = "{Local deterministic model of singlet state correlations based on relaxing measurement independence}",
    eprint = "1007.5518",
    archivePrefix = "arXiv",
    primaryClass = "quant-ph",
    doi = "10.1103/PhysRevLett.105.250404",
    journal = "Phys. Rev. Lett.",
    volume = "105",
    pages = "250404",
    year = "2010",
    note = "{arXiv:1007.5518 [quant-ph]; [Erratum: Phys.Rev.Lett. 116, 219902 (2016)]}",
}

@article{Hall:2015lil,
    author = "Hall, Michael J. W.",
    title = "{The Significance of Measurement Independence for Bell Inequalities and Locality}",
    eprint = "1511.00729",
    archivePrefix = "arXiv",
    primaryClass = "quant-ph",
    doi = "10.1007/978-3-319-31299-6_11",
    journal = "Fundam. Theor. Phys.",
    volume = "183",
    pages = "189--204",
    year = "2016",
    note = "{arXiv:1511.00729 [quant-ph]}"
}

@incollection{Bell:1977,
    author = "Bell, J. S.",
    title = "{Free variables and local causality}",
    booktitle = "{Speakable and Unspeakable in Quantum Mechanics}",
    edition = "2",
    publisher = "Cambridge University Press",
    pages = "100--104",
    year = "2004",
    doi = "10.1017/CBO9780511815676.014"
}

@article{Kumar:2023xpx,
    author = "Kumar, D. and Sharma, S. and Moskal, P.",
    collaboration = "J-PET",
    title = "{Experimental observation of polarization correlation of entangled photons from positronium atom using J-PET detector}",
    doi = "10.22323/1.449.0564",
    journal = "PoS",
    volume = "EPS-HEP2023",
    pages = "564",
    year = "2024"
}

@article{Moskal:2024fpv,
    author = "Moskal, Pawe{\l} and others",
    title = "{Nonmaximal entanglement of photons from positron-electron annihilation demonstrated using a plastic PET scanner}",
    eprint = "2407.08574",
    archivePrefix = "arXiv",
    primaryClass = "nucl-ex",
    doi = "10.1126/sciadv.ads3046",
    journal = "Sci. Adv.",
    volume = "11",
    number = "18",
    pages = "ads3046",
    year = "2025",
    note = "{arXiv:2407.08574 [nucl-ex]}"
}

@article{Scarani:2006sob,
    author = "Scarani, Valerio",
    title = "{Feats, Features and Failures of the PR-box}",
    eprint = "quant-ph/0603017",
    archivePrefix = "arXiv",
    doi = "10.1063/1.2219371",
    journal = "AIP Conf. Proc.",
    volume = "844",
    pages = "309--320",
    month = "3",
    year = "2006",
    note = "{arXiv:quant-ph/0603017}"
}

@article{Barr:2024djo,
    author = "Barr, Alan J. and Fabbrichesi, Marco and Floreanini, Roberto and Gabrielli, Emidio and Marzola, Luca",
    title = "{Quantum entanglement and Bell inequality violation at colliders}",
    eprint = "2402.07972",
    archivePrefix = "arXiv",
    primaryClass = "hep-ph",
    doi = "10.1016/j.ppnp.2024.104134",
    journal = "Prog. Part. Nucl. Phys.",
    volume = "139",
    pages = "104134",
    year = "2024",
    note = "{arXiv:2402.07972 [hep-ph]}"
}

@article{Gazdzicki:2026grg,
    author = "Gazdzicki, Marek and Giacosa, Francesco and Piesowicz, Pawel",
    title = "{Symmetric Locality as a Tetrahedron: A Symmetry-Reduced Geometric Representation of the (3,3,2,2) Bell Scenario}",
    eprint = "2605.03104",
    archivePrefix = "arXiv",
    primaryClass = "quant-ph",
    month = "5",
    year = "2026",
    note = "{arXiv:2605.03104 [quant-ph]}"
}

@article{Masanes:2005njk,
    author = "Masanes, Ll. and Acin, A. and Gisin, N.",
    title = "{General properties of nonsignaling theories}",
    eprint = "quant-ph/0508016",
    archivePrefix = "arXiv",
    doi = "10.1103/PhysRevA.73.012112",
    journal = "Phys. Rev. A",
    volume = "73",
    number = "1",
    pages = "012112",
    year = "2006",
    note = "{arXiv:quant-ph/0508016}"
}

@article{Navascues:2007zcm,
    author = "Navascu{\'e}s, Miguel and Pironio, Stefano and Ac{\'\i}n, Antonio",
    title = "{Bounding the Set of Quantum Correlations}",
    eprint = "quant-ph/0607119",
    archivePrefix = "arXiv",
    doi = "10.1103/PhysRevLett.98.010401",
    journal = "Phys. Rev. Lett.",
    volume = "98",
    number = "1",
    pages = "010401",
    year = "2007",
    note = "{arXiv:quant-ph/0607119}"
}

@article{Acin:2008nje,
    author = "Ac{\'\i}n, Antonio and Pironio, Stefano and Navascu{\'e}s, Miguel",
    title = "{A convergent hierarchy of semidefinite programs characterizing the set of quantum correlations}",
    eprint = "0803.4290",
    archivePrefix = "arXiv",
    primaryClass = "quant-ph",
    doi = "10.1088/1367-2630/10/7/073013",
    journal = "New J. Phys.",
    volume = "10",
    number = "7",
    pages = "073013",
    year = "2008",
    note = "{arXiv:0803.4290 [quant-ph]}"
}

@article{Barr:2021zcp,
    author = "Barr, Alan J.",
    title = "{Testing Bell inequalities in Higgs boson decays}",
    eprint = "2106.01377",
    archivePrefix = "arXiv",
    primaryClass = "hep-ph",
    doi = "10.1016/j.physletb.2021.136866",
    journal = "Phys. Lett. B",
    volume = "825",
    pages = "136866",
    year = "2022",
    note = "{arXiv:2106.01377 [hep-ph]}"
}

@article{Rauch:2018rvx,
    author = "Rauch, Dominik and others",
    title = "{Cosmic Bell Test Using Random Measurement Settings from High-Redshift Quasars}",
    eprint = "1808.05966",
    archivePrefix = "arXiv",
    primaryClass = "quant-ph",
    doi = "10.1103/PhysRevLett.121.080403",
    journal = "Phys. Rev. Lett.",
    volume = "121",
    number = "8",
    pages = "080403",
    year = "2018",
    note = "{arXiv:1808.05966 [quant-ph]}"
}

@article{Handsteiner:2016ulx,
    author = "Handsteiner, Johannes and others",
    title = "{Cosmic Bell Test: Measurement Settings from Milky Way Stars}",
    eprint = "1611.06985",
    archivePrefix = "arXiv",
    primaryClass = "quant-ph",
    reportNumber = "PREPRINT-MIT-CTP-4854, Preprint MIT-CTP-4854",
    doi = "10.1103/PhysRevLett.118.060401",
    journal = "Phys. Rev. Lett.",
    volume = "118",
    number = "6",
    pages = "060401",
    year = "2017",
    note = "{arXiv:1611.06985 [quant-ph]}"
}

@inproceedings{Price:1996ix,
    author = "Price, Huw",
    title = "{Locality, independence and the pro - liberty bell}",
    booktitle = "{10th International Congress of Logic, Methodology and Philosophy of Science}",
    eprint = "quant-ph/9602020",
    archivePrefix = "arXiv",
    month = "2",
    year = "1996",
    note = "{arXiv:quant-ph/9602020}"
}

@article{Waegell:2025lcz,
    author = "Waegell, Mordecai and McQueen, Kelvin J.",
    title = "{From statistical dependence to the space of possible superdeterministic theories}",
    eprint = "2509.23047",
    archivePrefix = "arXiv",
    primaryClass = "quant-ph",
    doi = "10.1007/s13194-025-00693-x",
    journal = "Eur. J. Phil. Sci.",
    volume = "15",
    number = "4",
    pages = "56",
    year = "2025",
    note = "{arXiv:2509.23047 [quant-ph]}"
}

@article{Brans:1988,
    author = "Brans, Carl H.",
    title = "{Bell's theorem does not eliminate fully causal hidden variables}",
    journal = "Int. J. Theor. Phys.",
    volume = "27",
    pages = "219--226",
    year = "1988",
    doi = "10.1007/BF00670750"
}

@article{Degorre:2005uzg,
    author = "Degorre, Julien and Laplante, Sophie and Roland, J{\'e}r{\'e}mie",
    title = "{Simulating quantum correlations as a distributed sampling problem}",
    eprint = "quant-ph/0507120",
    archivePrefix = "arXiv",
    doi = "10.1103/PhysRevA.72.062314",
    journal = "Phys. Rev. A",
    volume = "72",
    pages = "062314",
    year = "2005",
    note = "{arXiv:quant-ph/0507120}"
}

@inproceedings{Giacosa:2026yux,
    author = "Giacosa, Francesco",
    title = "{From breakfast, lunch, and dinner to the Bell-inequality tetrahedron}",
    eprint = "2609.14436",
    archivePrefix = "arXiv",
    primaryClass = "quant-ph",
    month = "9",
    year = "2026",
    note = "{arXiv:2609.14436 [quant-ph]}"
}

@article{Gazdzicki:2026dev,
    author = "Gazdzicki, Marek and Giacosa, Francesco",
    title = "{Performance in Symmetry-Restricted Searches for Post-Quantum Correlations}",
    eprint = "2609.15705",
    archivePrefix = "arXiv",
    primaryClass = "quant-ph",
    month = "9",
    year = "2026",
    note = "{arXiv:2609.15705 [quant-ph]}"
}

@article{BIGBellTest:2018ebd,
    author = "Abell{\'a}n, C. and others",
    collaboration = "BIG Bell Test",
    title = "{Challenging local realism with human choices}",
    eprint = "1805.04431",
    archivePrefix = "arXiv",
    primaryClass = "quant-ph",
    doi = "10.1038/s41586-018-0085-3",
    journal = "Nature",
    volume = "557",
    number = "7704",
    pages = "212--216",
    year = "2018",
    note = "{arXiv:1805.04431 [quant-ph]}"
}

@article{Masina:2024qag,
    author = "Masina, Isabella and Lo Presti, Giuseppe and Robbiati, Matteo and Grossi, Michele",
    title = "{Simulating Bell inequalities with Qibo}",
    eprint = "2501.01434",
    archivePrefix = "arXiv",
    primaryClass = "physics.ed-ph",
    doi = "10.1088/1361-6404/adcd13",
    journal = "Eur. J. Phys.",
    volume = "46",
    number = "3",
    pages = "035401",
    year = "2025",
    note = "{arXiv:2501.01434 [physics.ed-ph]}"
}

@article{Clauser:1978ng,
    author = "Clauser, John F. and Shimony, Abner",
    title = "{Bell's theorem: Experimental tests and implications}",
    doi = "10.1088/0034-4885/41/12/002",
    journal = "Rept. Prog. Phys.",
    volume = "41",
    pages = "1881--1927",
    year = "1978"
}

@article{Clauser:1969ny,
    author = "Clauser, John F. and Horne, Michael A. and Shimony, Abner and Holt, Richard A.",
    title = "{Proposed experiment to test local hidden variable theories}",
    doi = "10.1103/PhysRevLett.23.880",
    journal = "Phys. Rev. Lett.",
    volume = "23",
    pages = "880--884",
    year = "1969"
}

@book{Sakurai:2011zz,
    author = "Sakurai, J. J. and Napolitano, Jim",
    title = "{Modern Quantum Mechanics}",
    edition = "3",
    publisher = "Cambridge University Press",
    doi = "10.1017/9781108587280",
    isbn = "978-1-108-47322-4",
    year = "2020"
}

@article{Wigner:1970,
    author = "Wigner, Eugene P.",
    title = "{On Hidden Variables and Quantum Mechanical Probabilities}",
    journal = "Am. J. Phys.",
    volume = "38",
    number = "8",
    pages = "1005--1009",
    year = "1970",
    doi = "10.1119/1.1976526"
}

@article{Home:2014vys,
    author = "Home, Dipankar and Saha, Debashis and Das, Siddhartha",
    title = "{Multipartite Bell-type Inequality by Generalizing Wigner's Argument}",
    eprint = "1410.7936",
    archivePrefix = "arXiv",
    primaryClass = "quant-ph",
    doi = "10.1103/PhysRevA.91.012102",
    journal = "Phys. Rev. A",
    volume = "91",
    pages = "012102",
    year = "2015",
    note = "{arXiv:1410.7936 [quant-ph]}"
}

@article{Hess:2017mwi,
    author = "Hess, Karl and De Raedt, Hans and Michielsen, Kristel",
    title = "{Analysis of Wigner's Set Theoretical Proof for Bell-type inequalities}",
    eprint = "1612.03606",
    archivePrefix = "arXiv",
    primaryClass = "quant-ph",
    doi = "10.4236/jmp.2017.81005",
    journal = "J. Mod. Phys.",
    volume = "8",
    pages = "57--67",
    year = "2017",
    note = "{arXiv:1612.03606 [quant-ph]}"
}

@article{BellShimonyHorneClauser:1985,
    author = "Bell, J. S. and Shimony, Abner and Horne, Michael A. and Clauser, John F.",
    title = "{An Exchange on Local Beables}",
    journal = "Dialectica",
    volume = "39",
    number = "2",
    pages = "85--110",
    year = "1985",
    doi = "10.1111/j.1746-8361.1985.tb01249.x"
}

@book{Maudlin:2011,
    author = "Maudlin, Tim",
    title = "{Quantum Non-Locality and Relativity: Metaphysical Intimations of Modern Physics}",
    edition = "3",
    publisher = "Wiley-Blackwell",
    year = "2011",
    doi = "10.1002/9781444396973"
}

@article{SenValentini:2020,
    author = "Sen, Indrajit and Valentini, Antony",
    title = "{Superdeterministic hidden-variables models II: conspiracy}",
    journal = "Proc. Roy. Soc. A",
    volume = "476",
    pages = "20200214",
    year = "2020",
    doi = "10.1098/rspa.2020.0214",
    eprint = "2003.12195",
    archivePrefix = "arXiv",
    primaryClass = "quant-ph",
    number = "2243",
    note = "{arXiv:2003.12195 [quant-ph]}"
}

@article{Giacosa:2007bs,
    author = "Giacosa, Francesco and Gutsche, Thomas and Lyubovitskij, Valery E.",
    title = "{On the two-photon decay width of the sigma meson}",
    eprint = "0710.3403",
    archivePrefix = "arXiv",
    primaryClass = "hep-ph",
    doi = "10.1103/PhysRevD.77.034007",
    journal = "Phys. Rev. D",
    volume = "77",
    pages = "034007",
    year = "2008",
    note = "{arXiv:0710.3403 [hep-ph]}"
}

@book{tHooft:2006usj,
    author = "'t Hooft, Gerard",
    title = "{The Cellular Automaton Interpretation of Quantum Mechanics}",
    eprint = "1405.1548",
    archivePrefix = "arXiv",
    primaryClass = "quant-ph",
    doi = "10.1007/978-3-319-41285-6",
    publisher = "Springer",
    series = "Fundamental Theories of Physics",
    volume = "185",
    isbn = "978-3-319-41285-6",
    year = "2016",
    note = "{arXiv:1405.1548 [quant-ph]}"
}

@article{Ryu:2025kde,
    author = "Ryu, Junghee and Lee, Jinhyoung and Ryu, Hoon",
    title = "{An approach using geometric diagrams to generic Bell inequalities with multiple observables}",
    eprint = "2510.05622",
    archivePrefix = "arXiv",
    primaryClass = "quant-ph",
    doi = "10.1038/s41598-025-14814-2",
    journal = "Sci. Rep.",
    volume = "15",
    number = "1",
    pages = "31116",
    year = "2025"
}

@article{Rodrigues:2017sbc,
    author = "Rodrigues, Nishant and Lackey, Brad",
    title = "{Nonlocal games, synchronous correlations, and Bell inequalities}",
    eprint = "1707.06200",
    archivePrefix = "arXiv",
    primaryClass = "quant-ph",
    month = "7",
    year = "2017"
}

@article{Ciepielewski:2020lav,
    author = "Ciepielewski, G. S. and Okon, E. and Sudarsky, D.",
    title = "{On Superdeterministic Rejections of Settings Independence}",
    eprint = "2008.00631",
    archivePrefix = "arXiv",
    primaryClass = "quant-ph",
    journal = "Brit. J. Phil. Sci.",
    volume = "74",
    number = "2",
    pages = "435--467",
    year = "2023",
    doi = "10.1086/714819",
    note = "{arXiv:2008.00631 [quant-ph]}"
}

@article{Gallicchio:2013,
    author = "Gallicchio, Jason and Friedman, Andrew S.
              and Kaiser, David I.",
    title = "{Testing Bell's Inequality with Cosmic Photons:
              Closing the Setting-Independence Loophole}",
    eprint = "1310.3288",
    archivePrefix = "arXiv",
    primaryClass = "quant-ph",
    journal = "Phys. Rev. Lett.",
    volume = "112",
    pages = "110405",
    year = "2014",
    doi = "10.1103/PhysRevLett.112.110405"
}

\end{document}